\documentclass[journal=jpccck,manuscript=article,compress,layout=onecolumn]{achemso}
\usepackage[utf8]{inputenc}
\usepackage{array}
\usepackage{wrapfig}
\usepackage{multirow}
\usepackage{tabularx}
\usepackage{soul}

\author{Jhionathan de Lima}
\affiliation[Federal University of Paraná]
{Department of Physics, Federal University of Paraná, UFPR, Curitiba, PR, 81531-980, Brazil.}
\alsoaffiliation[CICTI]
{Interdisciplinary Center for Science, Technology, and Innovation (CICTI),  Federal University of Paraná,  UFPR, Curitiba, PR, 81530-000, Brazil.}

\author{Raphael M. Tromer}
\affiliation[University of Brasília]
{Institute of Physics, University of Brasília, Brasília, DF, Brazil}
\alsoaffiliation[State University of Campinas]
{Center for Computational Engineering and Sciences, State University of Campinas, Campinas, SP, 13083-970, Brazil}

\author{Cristiano F. Woellner}
\email{woellner@ufpr.br}
\affiliation[Federal University of Paraná]
{Department of Physics, Federal University of Paraná, UFPR, Curitiba, PR, 81531-980, Brazil.}
\alsoaffiliation[CICTI]
{Interdisciplinary Center for Science, Technology, and Innovation (CICTI),  Federal University of Paraná,  UFPR, Curitiba, PR, 81530-000, Brazil.}

\title{2DTo3D: An Automated Machine-Learning Workflow for Exploring Compression-Induced Transformations of Layered Materials}
\usepackage{xcolor}

\usepackage{graphicx}
\usepackage{siunitx}   
\DeclareSIUnit\angstrom{\protect \text {Å}}
\DeclareSIUnit{\atom}{atom} 
\usepackage[version=4]{mhchem}  % Formula subscripts using \ce{}
\usepackage{breakurl}
\usepackage{float}
\usepackage{booktabs}
\usepackage[
    colorlinks=true,      
    linkcolor=magenta,       
    citecolor=magenta,       
    filecolor=black,       
    urlcolor=magenta,       
    pdfpagemode=UseNone  
]{hyperref}
\usepackage{multirow}

\begin{document}

%%%%%%%%%%%%%%%%%%%%%%%%%%%%%%%%%%%%%%%%%%%%%%%%%%%%%%%%%%%%%%%%%%%%%
%% The "tocentry" environment can be used to create an entry for the
%% graphical table of contents. It is given here as some journals
%% require that it is printed as part of the abstract page. It will
%% be automatically moved as appropriate.
%%%%%%%%%%%%%%%%%%%%%%%%%%%%%%%%%%%%%%%%%%%%%%%%%%%%%%%%%%%%%%%%%%%%%
\begin{tocentry}

\includegraphics[width=1.0\linewidth]{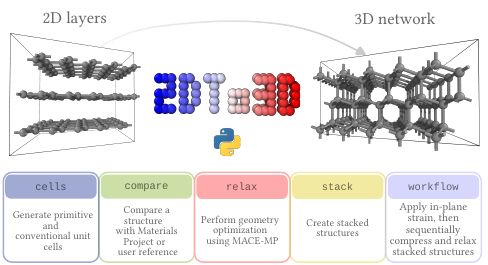}

\end{tocentry}
%%%%%%%%%%%%%%%%%%%%%%%%%%%%%%%%%%%%%%%%%%%%%%%%%%%%%%%%%%%%%%%%%%%%%
%% The abstract environment will automatically gobble the contents
%% if an abstract is not used by the target journal.
%%%%%%%%%%%%%%%%%%%%%%%%%%%%%%%%%%%%%%%%%%%%%%%%%%%%%%%%%%%%%%%%%%%%%

\begin{abstract}
The exploration of structural transformations from layered 2D materials into 3D networks offers opportunities for discovering new materials and identifying potential synthesis pathways. However, investigating these transformations often requires extensive manual structure preparation and computationally demanding atomistic simulations. Here, we present 2DTo3D, an open-source Python package that automates this process using universal machine-learning interatomic potentials, enabling structural exploration at a lower computational cost than conventional first-principles approaches. The package integrates structure manipulation, atomistic simulations, and crystallographic analysis, including automated comparison with structures in the Materials Project database. Validation across diverse 2D precursors demonstrated the recovery of known 3D covalent and layered phases, as well as the generation of unmatched candidates, including systems resembling previously proposed carbon allotropes. The results also highlight the influence of stacking arrangements and in-plane strain on the resulting candidates, showing that the workflow does not impose the formation of 3D covalent networks and accommodates different structural outcomes, including the preservation of layered phases. Overall, 2DTo3D provides a flexible and computationally efficient tool for exploring compression-induced transformations, identifying potential 2D precursors, and generating candidate 3D lattices for further investigation.
\end{abstract}

\section{Introduction}

Two-dimensional (2D) materials have attracted considerable attention due to their unique chemical and physical properties, which emerge from their atomic-scale thickness and reduced dimensionality~\cite{Bhimanapati2015recente,CastroNeto2009thelectronic,Akinwande2017areview,Wang2012electronics}. Since the experimental isolation of graphene~\cite{Novoselov2004electric}, a wide range of 2D materials have been synthesized and investigated for applications in nanoelectronics, optoelectronics, sensing, energy storage, and catalysis~\cite{Fiori2014electronics,Anichini2018chemical,Li2022two,Seh2017combining}. In parallel, computational methods, particularly density functional theory (DFT), have played a central role in predicting new structures, understanding their properties, and guiding experimental efforts~\cite{Haastrup2018thecomputational,Mounet2018two}. Beyond these foundational capabilities, however, computational approaches can also explore alternative structural configurations and varying dimensionalities as routes to tailoring material properties~\cite{Momeni2020multiscale}.

Dimensionality is a key factor in determining material properties and can itself be exploited as a design parameter. For example, stacking and twisting multiple 2D layers can generate Moiré superlattices, which give rise to distinctive electronic phenomena that cannot emerge from an isolated monolayer through interlayer coupling~\cite{Cao2018correlated,Cao2018unconventional}. More generally, changing the dimensionality of a material can modify its atomic coordination and bonding topology, potentially enabling properties inaccessible in its original configuration~\cite{Wen2010exploring}. This motivates the exploration of routes to transform established 2D materials into three-dimensional (3D) structures.

In conventional layered materials, atoms are strongly bonded within individual sheets, whereas adjacent layers are often held together primarily by relatively weak van der Waals (vdW) interactions. Although this anisotropic bonding underlies characteristic properties such as easy cleavage and distinct in-plane and out-of-plane mechanical responses, stacking alone does not necessarily produce a covalently connected 3D framework~\cite{Huang2025understanding,Wang2024stacking}. Depending on their composition and arrangement, stacked layers may retain their original structure, form new interlayer bonds, or undergo extensive reconstruction~\cite{Fox2023stacking,Guo2020stacking}. Establishing covalent connectivity between layers can substantially modify atomic coordination and the overall material behavior, but may require significant atomic rearrangements that are challenging to achieve experimentally. Consequently, converting existing 2D materials into 3D architecture represents a promising avenue for exploring new bonding configurations and material functionalities.

The conversion of layered structures into 3D networks has been demonstrated through several experimental approaches. A prominent example is the transformation of graphite into diamond under high-pressure and high-temperature conditions, in which the bonding topology changes from predominantly $\mathrm{sp^2}$-bonded sheets to a 3D $\mathrm{sp^3}$-bonded lattice~\cite{Khaliullin2011nucleation,Luo2022coherent}. Beyond pressure-induced transformations, experiments have demonstrated that covalent connectivity between adjacent layers can also be established through chemical reactions. For example, light-induced [2+2] cycloaddition has enabled the reversible conversion of layered covalent organic frameworks (COFs) into crystalline 3D configurations~\cite{Jadhav2020transformation}. More recently, chemical reconstruction of boron-linked COFs has enabled the conversion of sheets into 3D frameworks through changes in boron coordination and network topology~\cite{Wang20242d}. Experimental studies have also demonstrated the formation of covalently bonded molecular architectures with both lateral and out-of-plane connectivity through on-surface cycloaddition reactions~\cite{Ding2023extending}. Complementing these experimental advances, computational studies have explored compression-induced transformations of other 2D precursors. For example, stacked graphenylene monolayers have been transformed computationally into 3D carbon structures, including tubulanes and the bcc-\ce{C6}\cite{Tromer2024transforming}. Similar computational approaches have also been applied to other 2D precursors, including theoretically proposed irida-graphene~\cite{Felix20253d} and experimentally synthesized graphyne~\cite{Bu2014ametallic} and nitrogenated holey graphene~\cite{deLima2026computational}.

Despite these advances, the systematic exploration of compression-induced transformations of layered materials remains computationally demanding, as it typically requires repeated structural relaxations over a series of compression steps. Although DFT calculations provide a reliable framework for evaluating atomic structures and energetics, their computational cost can limit the systematic investigation of multiple precursors and transformation pathways. Semiempirical methods, such as those implemented in the Molecular Orbital PACkage (MOPAC)~\cite{Stewart1990mopac}, offer a more computationally affordable alternative, but their approximations may limit transferability across chemical compositions and complex bonding rearrangements~\cite{Stewart2012optimization}. Classical empirical force fields face similar challenges when describing changes in atomic coordination and the formation of new bonds, particularly when these processes extend beyond their parameterization~\cite{Senftle2016thereax}. In this context, machine-learning interatomic potentials (MLIPs) offer a promising alternative by combining computational efficiency with accuracy approaching that of DFT within their domains of applicability~\cite{Behler2016perspective,Butler2018machine}. In particular, universal MLIPs (uMLIPs) can be applied across diverse chemical systems, making them attractive for exploring transformations involving different elements and bonding environments~\cite{Chen2019graph,Chen2022auniversal,Deng2023chgnet,Batatia2025afoundation}. Nevertheless, their reliability under strong compression and in unusual coordination environments depends on the quality and scope of their training data~\cite{Loew2025universal}. Thus, uMLIPs provide a practical basis for automated structural exploration and candidate screening, while independent validation remains necessary to assess the reliability and stability of the predicted structures.

These considerations motivate the development of an automated and reusable workflow for exploring compression-induced structural transformations in layered materials using uMLIPs. Such a workflow can reduce manual effort, improve reproducibility, and facilitate systematic comparisons across different chemical compositions and bonding topologies, while accommodating outcomes ranging from covalent 3D networks to retained layered configurations.

Here, we introduce 2DTo3D, a Python-based package for exploring compression-induced transformations of layered materials using uMLIPs. The toolkit combines utility functions for multilayer stacking, structural relaxation, unit-cell generation, and structure comparison with a dedicated workflow for mechanical compression, including in-plane strain and progressive out-of-plane compression. The resulting candidates can be compared with known crystalline phases, including entries from the Materials Project database~\cite{Horton2025accelerated,Jain2013commentary}. We demonstrate its application to diverse 2D precursors, showing that it can recover known 3D crystalline phases, generate candidate structures resembling previously proposed carbon allotropes, and capture cases in which the layered character is retained. Its modular design also facilitates the integration of other uMLIPs, providing a flexible and extensible computational framework for exploring compression-induced transformations. The resulting structures can serve as starting points for higher-level electronic-structure calculations, including first-principles methods, and help guide experimental investigations of potential 2D-to-3D transformations.

\section{Package Architecture and Implementation}

2DTo3D is an open-source Python package designed to automate the exploration of compression-induced structural transformations in layered materials using uMLIPs. Its main dependencies include the Atomic Simulation Environment (ASE)~\cite{HjorthLarsen2017theatomic}, NumPy~\cite{Harris2020array}, Python Materials Genomics (pymatgen)~\cite{Ong2013python}, and MACE~\cite{Batatia2025afoundation}, with PyTorch~\cite{Paszke2019pytorch} serving as the computational backend for the interatomic potential. The toolkit integrates structure manipulation, geometry optimization, mechanical compression, and crystallographic analysis within a modular framework. MACE-MP is currently used as the default interatomic potential, while the modular design facilitates the integration of alternative uMLIPs.

\begin{figure}[h!]
	\centering
	\includegraphics[width=1.0\linewidth]{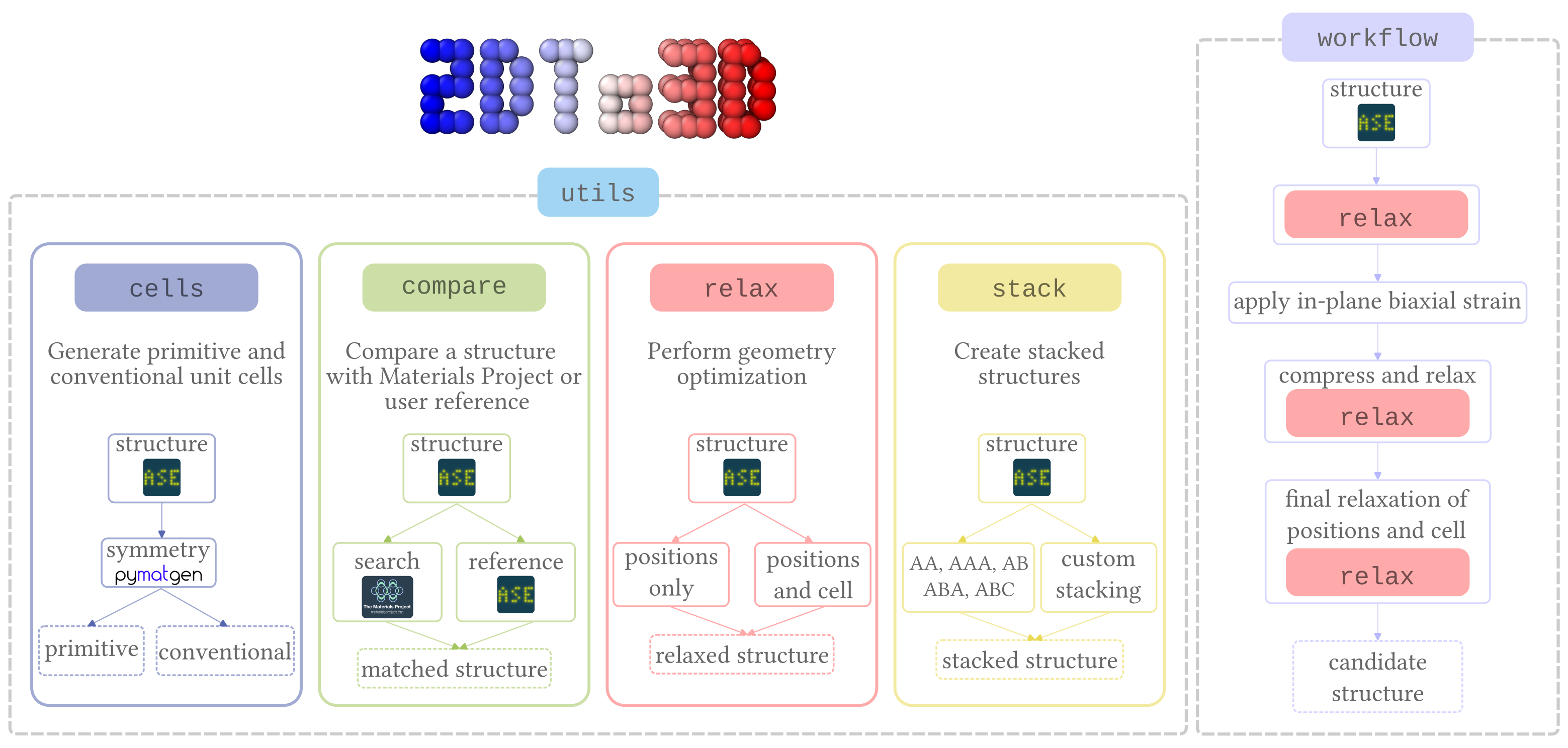}
    \caption{Schematic overview of the 2DTo3D package. There are two main modules, \texttt{utils} and \texttt{workflow}. The first provides independent tools for preparing, optimizing, and analyzing atomic structures, whereas the latter implements the sequential mechanical compression procedure.}
	\label{fig:workflow}
\end{figure}

\autoref{fig:workflow} provides an overview of the 2DTo3D package and its main components. It is organized into two modules, \texttt{utils} and \texttt{workflow}, which address complementary aspects of structural exploration. The \texttt{utils} module provides independent tools for structure preparation, optimization, and analysis, whereas the \texttt{workflow} module implements the mechanical compression procedure. This separation allows users to prepare multilayer structures using the package's stacking utilities or external software before submitting them to the compression workflow. The functionalities of the individual modules and submodules are described below, following the order presented in \autoref{fig:workflow}.

The \texttt{utils} module comprises four main functionalities: \texttt{cells}, \texttt{compare}, \texttt{relax}, and \texttt{stack}, all of which accept atomic structures in formats supported by ASE. The \texttt{cells} functionality performs symmetry analysis using the routines implemented in pymatgen to generate primitive and conventional unit cells. The identification of crystallographic symmetry relies on user-defined or default symmetry tolerances. Both representations are saved as Crystallographic Information Files (CIFs), facilitating comparisons with reference structures and providing standardized structural inputs for subsequent calculations.

The \texttt{compare} feature evaluates crystallographic similarity using the \texttt{StructureMatcher} class from pymatgen. Comparisons can be performed against a user-provided reference structure or entries retrieved from the MP database~\cite{Horton2025accelerated, Jain2013commentary}. The latter option requires an API key~\cite{Ong2015thematerials} to access the database. Structural matching is performed according to specified tolerances, which determine whether differences in lattice parameters, atomic positions, and crystal geometry are acceptable for considering two structures equivalent. When searching in the MP, 2DTo3D identifies candidate structures based on either the same reduced chemical formula or the same set of constituent elements as the input structure, depending on the selected search criteria. To prioritize more stable reference structures, candidates are examined in ascending order of energy above the convex hull, and the search terminates when the first structural match is found. The resulting report includes the MP identifier, space group, lattice parameters, energy above the convex hull, and the number of candidates examined. If requested, the matching structure is saved in the working directory as a CIF file named \texttt{<formula>\_<material\_id>\_<cell\_type>.cif}. When a user-provided reference structure is used instead, the code reports the match status and provides geometric and crystallographic information, including the space group, lattice parameters, and lattice angles.

The \texttt{relax} routine performs structural optimization by minimizing atomic forces, allowing users to optimize either atomic positions alone or both atomic positions and lattice vectors. The optimization algorithm can be selected from BFGS, LBFGS, and FIRE, while the force convergence threshold and maximum number of optimization steps can also be specified. The current implementation uses the \texttt{MACECalculator} interface, with MACE-MP as the default interatomic potential for evaluating energies and forces during relaxation. For these calculations, users can select the model size (small, medium, or large), numerical precision (float32 or float64), and computational device (cpu or cuda). When enabled, vdW interactions are included through the \texttt{TorchDFTD3Calculator} library using Grimme's D3 dispersion correction~\cite{Grimme2010aconsistent,Takamoto2022Towards}. The resulting relaxed structure is saved in a dedicated output directory in the extended XYZ format.

The \texttt{stack} functionality generates multilayer structures from an input monolayer using either user-defined parameters or predefined stacking arrangements. In the first mode, users specify the number of layers, the interlayer separation (in \unit{\angstrom}), the crystallographic direction along which the layers are stacked (\textit{a}, \textit{b}, or \textit{c}), and the lateral displacements of each layer relative to the first layer, expressed in fractional coordinates. These displacements are specified independently with respect to the first layer rather than cumulatively, allowing arbitrary stacking sequences to be constructed. Users can also apply rotations to individual layers relative to the first layer. Rotations are performed about the stacking direction and through the center of geometry of each layer, without modifying the unit cell. Consequently, periodicity is preserved only when the applied rotations are commensurate with the lattice, and a warning is issued when rotations are used. Alternatively, users can select one of five predefined stacking types: AA, AAA, AB, ABA, or ABC. In this mode, the number of layers is determined by the selected stacking type, while the interlayer separation and stacking direction can still be specified. The lateral displacements are automatically determined for the AB, ABA, and ABC arrangements, whereas AA and AAA require no lateral shifts.

For the predefined AB, ABA, and ABC arrangements, the algorithm identifies the 2D Bravais lattice of the input structure as oblique, rectangular, centered rectangular, square, or hexagonal. This classification is based on symmetry analysis within specified tolerances, accounting for deviations in atomic positions, lattice lengths, and lattice angles. The primitive lattice is determined from the translational symmetry of the structure, allowing non-primitive input cells to be handled consistently. The lateral displacement vectors are calculated from the reduced primitive lattice vectors and subsequently converted into fractional coordinates of the input cell. Consequently, the generated stacking arrangements are independent of the choice of input cell, including different cell orientations and non-primitive representations. The displacement rules implemented for each lattice type are summarized in ~\autoref{tab:stacking_shifts}, where $\mathbf{a}$ and $\mathbf{b}$ denote the reduced primitive lattice vectors, defined such that $|\mathbf{a}|\leq|\mathbf{b}|$ and the angle between them lies between \qty{60}{\degree} and \qty{90}{\degree}. All displacement vectors are defined relative to the first layer.

\begin{table}[h!]
	\centering
    \caption{Lateral displacement vectors used to generate the predefined stacking arrangements for each identified 2D Bravais lattice. The displacements for ABA and ABC correspond to the second and third layers, respectively, relative to the first layer.}
    \label{tab:stacking_shifts}
    \resizebox{0.50\linewidth}{!}{
    \begin{tabular}{lccc}
    \toprule
    2D Bravais lattice & AB & ABA & ABC \\
    \midrule
    Oblique & $\frac{a+b}{2}$ & $\frac{a+b}{2}$, 0 & $\frac{a+b}{2}$, $\frac{b}{2}$ \\
    Rectangular & $\frac{a}{2}$ & $\frac{a}{2}$, 0 & $\frac{a}{2}$, $\frac{a+b}{2}$ \\
    Centered rectangular & $\frac{a+b}{2}$ & $\frac{a+b}{2}$, 0 & $\frac{a+b}{2}$, $\frac{b}{2}$ \\
    Square & $\frac{a+b}{2}$ & $\frac{a+b}{2}$, 0 & $\frac{a+b}{2}$, $\frac{b}{2}$ \\
    Hexagonal & $\frac{a+b}{3}$ & $\frac{a+b}{3}$, 0 & $\frac{a+b}{3}$, $\frac{2(a+b)}{3}$ \\
    \bottomrule
    \end{tabular}
    }
    \end{table}

For hexagonal lattices, the AB and ABC arrangements correspond to the conventional Bernal and rhombohedral stacking sequences, respectively, with lateral shifts associated with the triangular-hole sites. For the other lattices, the implemented displacement rules are conventions validated for selected systems, rather than stacking sequences uniquely determined by symmetry. The software therefore issues warnings for these lattice types to inform users of the assumptions involved. In addition, the predefined stacking types introduce only lateral displacements and do not account for layer rotations or mirror operations. Such arrangements must be constructed using the manual stacking mode or other structure-preparation tools~\cite{AguilarSpndola2026nookiin,Zhang2025pyhtstack,Aditya2026mlm}. An additional consideration concerns the periodic representation of the ABA sequence. Because the first and third layers have the same lateral displacement, periodic boundary conditions produce an AA contact across the cell boundary. For a periodically repeated ABAB sequence, the two-layer AB configuration is therefore the more appropriate representation.

\begin{figure}[h!]
	\centering
	\includegraphics[width=1.0\linewidth]{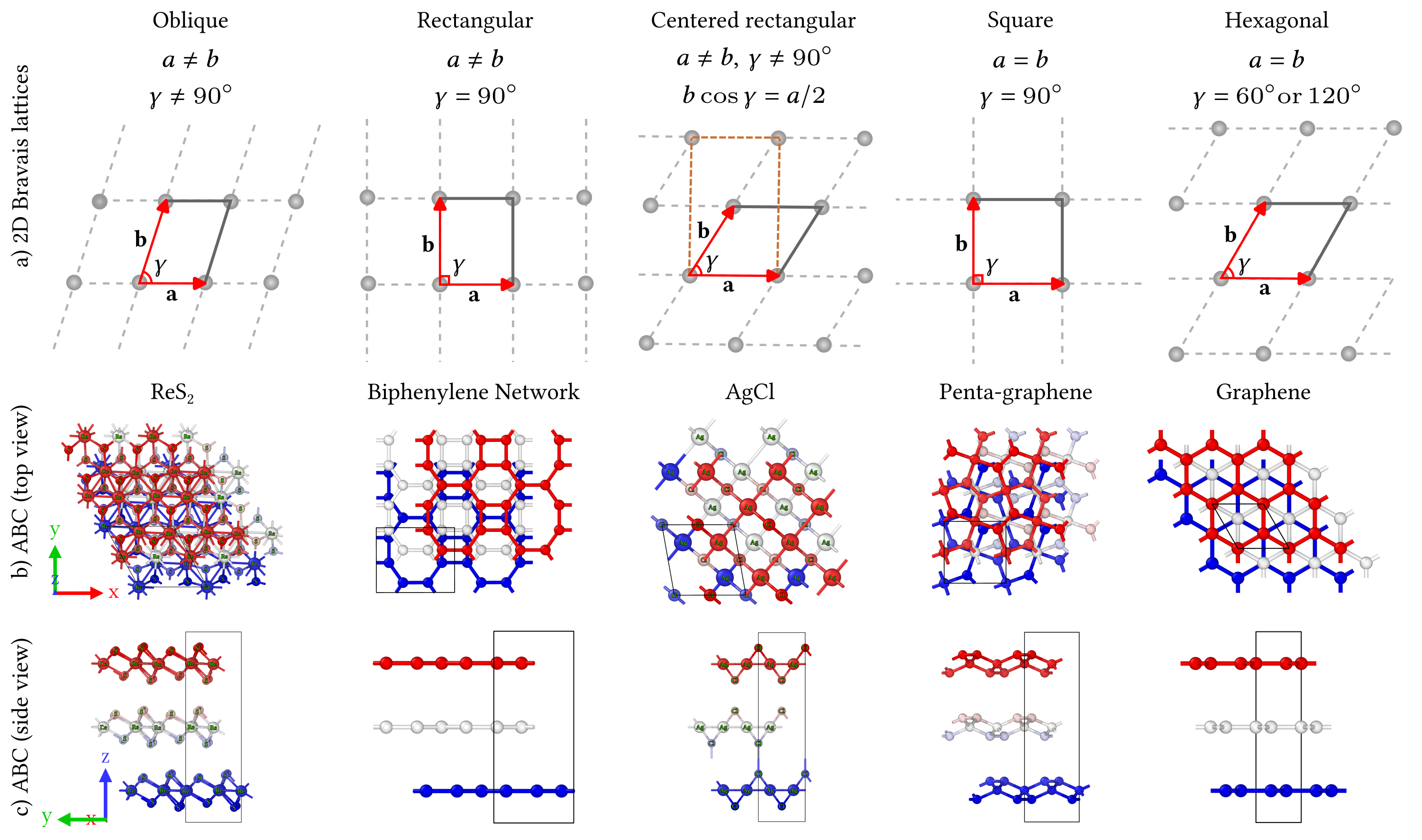}
    \caption{(a) Schematic representations of the five 2D Bravais lattices supported by the \texttt{stack} functionality. (b,c) Top and side views, respectively, of the ABC stacking arrangements generated for representative materials belonging to each lattice type. Atoms are colored according to their out-of-plane coordinates using a blue--white--red color scale, such that the three layers in the ABC arrangement are generally distinguished by blue, white, and red, respectively. The ABC configuration illustrates the lateral displacements between successive layers. The corresponding AB and ABA arrangements can be obtained by selecting the appropriate layer sequences.}
	\label{fig:stack_types}
\end{figure}

\autoref{fig:stack_types} illustrates the five 2D Bravais lattices supported by the \texttt{stack} functionality and the resulting ABC stacking arrangements for representative materials belonging to each lattice type. The top and side views highlight the lateral displacements between layers and the resulting arrangement. The ABC configuration is shown as a representative example because the simpler AA and AAA arrangements require no lateral shifts, while the AB and ABA configurations can be obtained from the same stacking scheme by considering the corresponding layer sequences.

The \texttt{workflow} module implements the sequential transformation of stacked structures through in-plane strain and out-of-plane compression, followed by structural relaxation. It accepts atomic structures in formats supported by ASE, allowing the input to originate from the \texttt{stack} functionality, an external package, or manual structure construction. This design separates structure preparation from the transformation procedure, enabling the workflow to be applied to a broad range of layered systems.

An optional initial relaxation can be performed using the \texttt{relax} functionality, optimizing either atomic positions alone or both atomic positions and lattice vectors. The vdW interactions can be enabled or disabled for all relaxation steps throughout the workflow, following the dispersion-correction approach described for the \texttt{relax} functionality. Subsequently, biaxial in-plane strain is applied by scaling the in-plane lattice vectors according to a user-defined factor, followed by atomic relaxation at the strained cell. The out-of-plane compression stage then proceeds incrementally along the selected stacking direction. At each step, the interlayer separation is reduced according to the specified compression rate, and the atomic positions are relaxed while the cell is kept fixed. This stepwise procedure allows the structure to respond to increasing compression through atomic rearrangements and the formation of new interlayer bonds. The structures generated at successive compression steps are saved in the extended XYZ format, allowing the structural evolution throughout the compression process to be analyzed.

Two compression termination modes are available. In the \texttt{fixed} mode, the procedure continues until a user-defined maximum number of compression steps is reached. In the \texttt{auto} mode, termination is controlled by the detection of newly formed interlayer bonds, allowing the compression to stop once a predefined bonding criterion is satisfied. Bond detection is performed using the ASE \texttt{NeighborList} functionality and the covalent radii of the constituent elements. A distance-based criterion identifies neighboring atoms as bonded when their separation falls below a threshold defined by a user-adjustable multiplier of the sum of their covalent radii. To distinguish interlayer bonds from bonds predominantly oriented within the layers, the absolute projection of each bond vector onto the stacking direction is evaluated. A bond is classified as interlayer only when the magnitude of this normalized projection exceeds a specified minimum value:
\begin{equation}
\left|\frac{\mathbf{r}_{ij}\cdot\hat{\mathbf{s}}}
{|\mathbf{r}_{ij}|}\right| \geq c_{\mathrm{min}},
\label{eq:bond_projection}
\end{equation}
where $\mathbf{r}_{ij}$ is the vector connecting atoms $i$ and $j$, $\hat{\mathbf{s}}$ is the unit vector along the stacking direction, and $c_{\mathrm{min}}$ is the minimum projection threshold. The default threshold of 0.50 corresponds to a maximum angle of $60^\circ$ between the bond vector and the stacking axis, accounting for bonds that are not perfectly perpendicular to the layers. To reduce premature termination due to transient atomic configurations, newly detected interlayer bonds must persist for a predefined number of consecutive compression steps. The \texttt{auto} mode can also be constrained by a maximum total compression distance, providing an additional safeguard against excessive compression.

It should be noted that the termination criteria used in either mode do not guarantee the formation of a stable 3D covalent structure. In particular, the \texttt{auto} mode relies exclusively on geometric criteria to identify candidate interlayer bonds during compression. These contacts may not be preserved during the subsequent full structural relaxation, and the resulting structure may retain a layered configuration. Therefore, the workflow explores compression-induced structural transformations without assuming that every layered input will necessarily evolve into a covalently connected 3D phase.

After the compression stage terminates, a final structural relaxation is performed using the \texttt{relax} functionality, optimizing both atomic positions and lattice vectors. The resulting candidate structure is saved in the workflow output directory in the extended XYZ format. This final optimization allows the atoms and simulation cell to adjust to the configuration obtained during compression, producing a relaxed candidate for subsequent unit-cell generation and structural comparison.

During the development of the 2DTo3D package, Anthropic's Claude (Sonnet 5.5, medium) was used as an AI-assisted programming tool to support code optimization, debugging, and implementation improvements. All code suggestions were reviewed, modified when necessary, and tested by the authors. All simulations, data analyses, interpretations, and scientific results presented in this work were independently generated and obtained by the authors using the implemented software and the computational methods described herein.

\section{Validation and Test Systems}

The validation of the 2DTo3D package was performed using a diverse set of 2D precursor systems, selected to encompass a broad range of chemical compositions and structural characteristics, including different Bravais lattices, with a predominance of hexagonal structures that reflects their high prevalence among known 2D materials~\cite{Haastrup2018thecomputational, Mounet2018two}. This selection allowed the workflow to be evaluated across systems with distinct bonding environments, lattice geometries, and chemical compositions, providing a diverse test set for exploring compression-induced structural transformations.

For each precursor, four stacking arrangements were investigated: AAA, AB, ABA, and ABC. All multilayer structures were generated using the \texttt{stack} functionality, with an initial interlayer separation of \qty{3.0}{\angstrom}. Each resulting structure was subsequently processed using the \texttt{workflow} module. Biaxial in-plane strain was systematically investigated using scaling factors ranging from 0.99 to 0.90, corresponding to compressive strains between \qty{1}{\percent} and \qty{10}{\percent}, in increments of \qty{1}{\percent}. For each strain condition, the \texttt{workflow} was executed with an initial relaxation of atomic positions, followed by incremental out-of-plane compression with a step size of \qty{0.05}{\angstrom}. The \texttt{auto} termination mode was employed to identify candidate interlayer bonds, using a bond-distance tolerance multiplier of 1.00, a minimum out-of-plane bond projection of 0.50, and a persistence requirement of five consecutive compression steps. The maximum total compression was limited to \qty{5.0}{\angstrom}. Atomic positions were optimized at each relaxation step using the BFGS algorithm, with a force convergence threshold of \qty{5e-3}{\eV\per\angstrom} and a maximum of 100 optimization steps per relaxation. The large MACE-MP model was employed with double precision (float64) on a CUDA-enabled device. Grimme's D3 dispersion correction was enabled throughout the \texttt{workflow}, including all relaxation stages.

After the compression procedure, the \texttt{cells} functionality was used to identify the primitive and conventional unit cells of the resulting candidate structures. Symmetry analysis was performed using a symmetry tolerance of \qty{0.01}{\angstrom} and an angular tolerance of \qty{5}{\degree}. The primitive cells were then subjected to an additional structural relaxation using the \texttt{relax} functionality, allowing both atomic positions and lattice vectors to vary. The maximum number of optimization steps was increased to 1000, while all other relaxation settings used in the \texttt{workflow} were retained.

Finally, the relaxed primitive cells were compared with structures in the MP database using the \texttt{compare} module. The structural matching procedure employed tolerances of \qty{0.01}{\angstrom} for symmetry, 0.2 for lattice, \qty{0.3}{\angstrom} for site matching, and \qty{5}{\degree} for angular comparisons. The search was performed using the chemical-system filter (chemsys), which retrieves reference structures containing the same set of chemical elements as the candidate. This comparison enabled the identification of crystallographically similar structures in the MP database and provided a common reference for evaluating the generated candidates across the different precursor systems. For 3D candidates with no corresponding matches in the MP database, an additional manual literature search was conducted based on their crystallographic features, particularly space groups and lattice parameters. When potential counterparts were identified, their crystallographic structures were retrieved from the corresponding publications and compared with the generated candidates using the same structural matching procedure.

\section{Results and Discussion}

\subsection{Recovery of Known 3D Structures}

The 2DTo3D workflow was applied to a diverse set of planar precursors, considering different initial stacking arrangements and biaxial strain conditions. The resulting structures were analyzed and compared with entries in the MP database to identify crystallographically similar phases. This subsection presents the cases in which the generated 3D candidates exhibited a match with at least one entry in the MP database.

An overview of the identified structures is provided in \autoref{tab:matched_structures}, which lists the 2D precursors, the corresponding MP entries, and the space groups assigned to both the generated candidates and their matches. Notably, all identified matches exhibit the same space group as their corresponding MP reference. This agreement indicates that the workflow can recover not only structures with similar atomic arrangements, but also their characteristic crystallographic symmetries. The results encompass a chemically diverse set of materials, ranging from elemental group-14 systems to binary compounds involving main-group and transition-metal elements. This diversity suggests that the approach is not restricted to a specific chemical family or precursor geometry.

Importantly, the identification of a match in the MP database establishes structural similarity rather than thermodynamic stability of the generated structure. In particular, the agreement in space group should be interpreted together with the structural matching procedure and its associated symmetry tolerances. Nevertheless, the consistent recovery of the reference space groups across the identified cases provides an additional indication of the structural correspondence between the generated candidates and known crystalline phases.

\begin{table}[h!]
\centering
\caption{Overview of the 3D candidates generated from the investigated 2D precursors and their corresponding matches in the Materials Project database. The space groups assigned to the generated candidates and the corresponding MP entries are reported for comparison.}
\label{tab:matched_structures}
\resizebox{0.75\linewidth}{!}{
\begin{tabular}{llll}
\toprule
2D precursor        & 3D candidate             & MP ID         & Space group (candidate/MP) \\
\midrule
Graphene            & Cubic C                  & mp-66         & $Fd\bar{3}m$ (227)/$Fd\bar{3}m$ (227) \\
Germanene           & Cubic Ge                 & mp-32         & $Fd\bar{3}m$ (227)/$Fd\bar{3}m$ (227) \\
Silicene            & Cubic Si                 & mp-149        & $Fd\bar{3}m$ (227)/$Fd\bar{3}m$ (227) \\
$h$-BN              & Cubic BN                 & mp-1639       & $F\bar{4}3m$ (216)/$F\bar{4}3m$ (216) \\
SiC                 & Cubic SiC                & mp-8062       & $F\bar{4}3m$ (216)/$F\bar{4}3m$ (216) \\
AlN                 & Cubic AlN                & mp-1700       & $F\bar{4}3m$ (216)/$F\bar{4}3m$ (216) \\
GaAs                & Cubic GaAs               & mp-2534       & $F\bar{4}3m$ (216)/$F\bar{4}3m$ (216) \\
SnSe                & Cubic SnSe               & mp-2693       & $Fm\bar{3}m$ (225)/$Fm\bar{3}m$ (225) \\
\ce{MoS2}           & Rhombohedral \ce{MoS2}   & mp-1434       & $R3m$ (160)/$R3m$ (160) \\
\bottomrule
\end{tabular}
}
\end{table}

\begin{figure}[h!]
	\centering
	\includegraphics[width=0.8\linewidth]{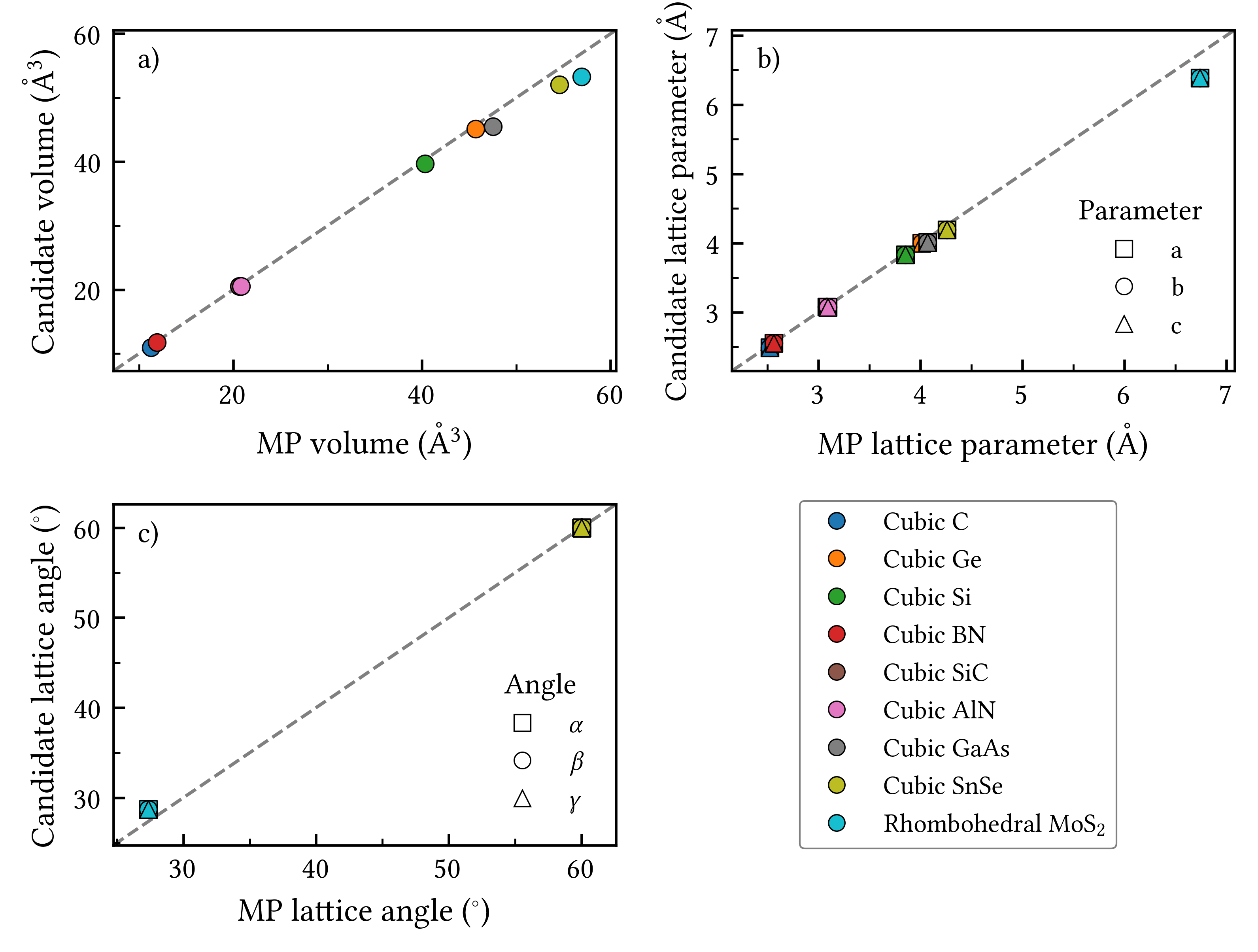}
    \caption{Parity plots comparing the (a) unit-cell volumes, (b) lattice parameters, and (c) lattice angles of the candidates generated by 2DTo3D with their corresponding Materials Project matches. The dashed lines indicate perfect agreement between the two datasets.}
	\label{fig:patiry_properties}
\end{figure}

To further assess the structural agreement between the generated candidates and their corresponding MP references, a parity analysis was performed considering the unit-cell volumes, lattice parameters, and lattice angles, as shown in \autoref{fig:patiry_properties}. For this purpose, both the candidate structures and their corresponding matches were standardized using pymatgen, with the same tolerances adopted in the structural comparison procedure. The comparison reveals an overall good agreement between the two datasets, with the generated structures generally exhibiting slightly smaller volumes than their MP counterparts. Most systems exhibit deviations below 3\%, indicating that the workflow can reproduce the characteristic volume of several known 3D phases with reasonable accuracy. Larger deviations are observed for cubic SnSe and rhombohedral \ce{MoS2}, with volume differences of approximately 5\% and 6\%, respectively.

A similar trend is observed in the lattice parameters, which are generally in close agreement with the MP references. For most systems, the relative deviations are below 2\%. \ce{MoS2} exhibits the largest difference in lattice parameters, consistent with its larger volume deviation. Regarding the lattice angles, the generated structures reproduce the reference values for most systems, further supporting the agreement in their crystallographic geometry. With the exception of \ce{MoS2}, all systems exhibit values close to \qty{60}{\degree}, resulting in a clustering of the corresponding data points in the parity plot. Some deviations are observed for \ce{MoS2}, for which the candidate also exhibits the largest differences in lattice parameters and volume.

\begin{figure}[h!]
    \centering
    \includegraphics[width=1.0\linewidth]{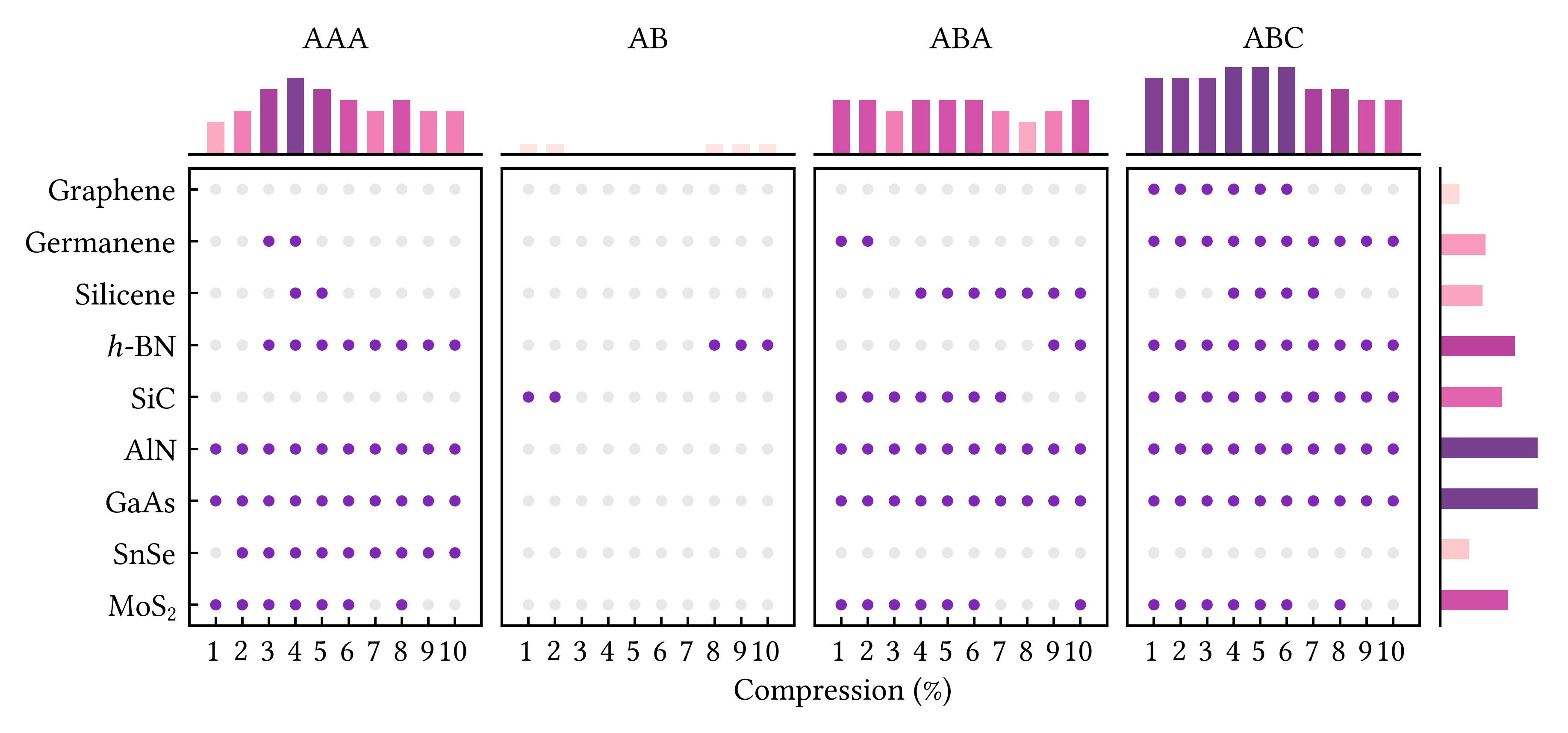}
    \caption{Overview of the stacking configurations and biaxial strain conditions investigated for each 2D precursor. In the main panels, purple markers indicate configurations that resulted in candidates with an identified match in the Materials Project database, whereas gray markers indicate configurations without an identified match. The upper marginal bar plots show the number of precursors yielding a match at each strain value for each stacking arrangement. The right-hand marginal bar plot shows the total number of successful precursor-stacking-strain combinations for each precursor. The \ce{MoS2} cases are included among the matched structures, although their final configurations retain a layered rather than a 3D covalent character.}
    \label{fig:success_cases}
\end{figure}

The dependence of the identified structures on the initial stacking arrangement and biaxial strain is summarized in \autoref{fig:success_cases}. The main panels distinguish configurations that resulted in candidates with an identified match in the MP database from those without an identified correspondence. The marginal plots provide complementary summaries of these results. The upper bar plots show the number of precursors yielding an MP match at each strain value for a given stacking arrangement, whereas the right-hand bar plot summarizes the total number of successful precursor-stacking-strain combinations for each precursor. Together, these distributions facilitate the identification of trends that may not be immediately apparent from the individual configurations.

Notably, a given precursor can converge to a structure matching an MP entry from multiple initial configurations. In other words, different stacking sequences and strain conditions can lead to structurally equivalent outcomes, indicating that the transformation is not necessarily associated with a unique initial configuration. The upper marginal plots further illustrate how the occurrence of successful matches varies across the investigated strain range. Similarly, the right-hand marginal plot highlights differences in the overall frequency of successful matches among the precursors. These observations suggest that exploring multiple initial conditions is important for identifying accessible structural pathways and increasing the probability of recovering known 3D phases.

For configurations that did not yield an identified match, the final relaxation frequently failed to preserve a well-defined 3D covalent network. Instead, the candidates underwent substantial atomic rearrangements and, in some cases, returned to predominantly layered configurations with considerable structural distortion. These outcomes highlight the role of the final relaxation stage in distinguishing configurations that retain the newly formed interlayer connectivity from those in which such connections are not preserved.

The behavior of \ce{MoS2} deserves separate consideration. Although its generated candidates were successfully matched to an MP entry, the resulting phase retains a layered character rather than forming a 3D covalent network. This is also reflected in the marginal distribution, which includes these cases among the successful matches. Thus, this precursor represents a successful structural match but not a covalent 2D-to-3D transformation. This observation highlights that the workflow does not inherently favor the formation of 3D covalent configurations, as the final relaxation may preserve the layered character of the precursor, depending on the resulting atomic arrangement.

\begin{figure}[h!]
    \centering
    \includegraphics[width=0.55\linewidth]{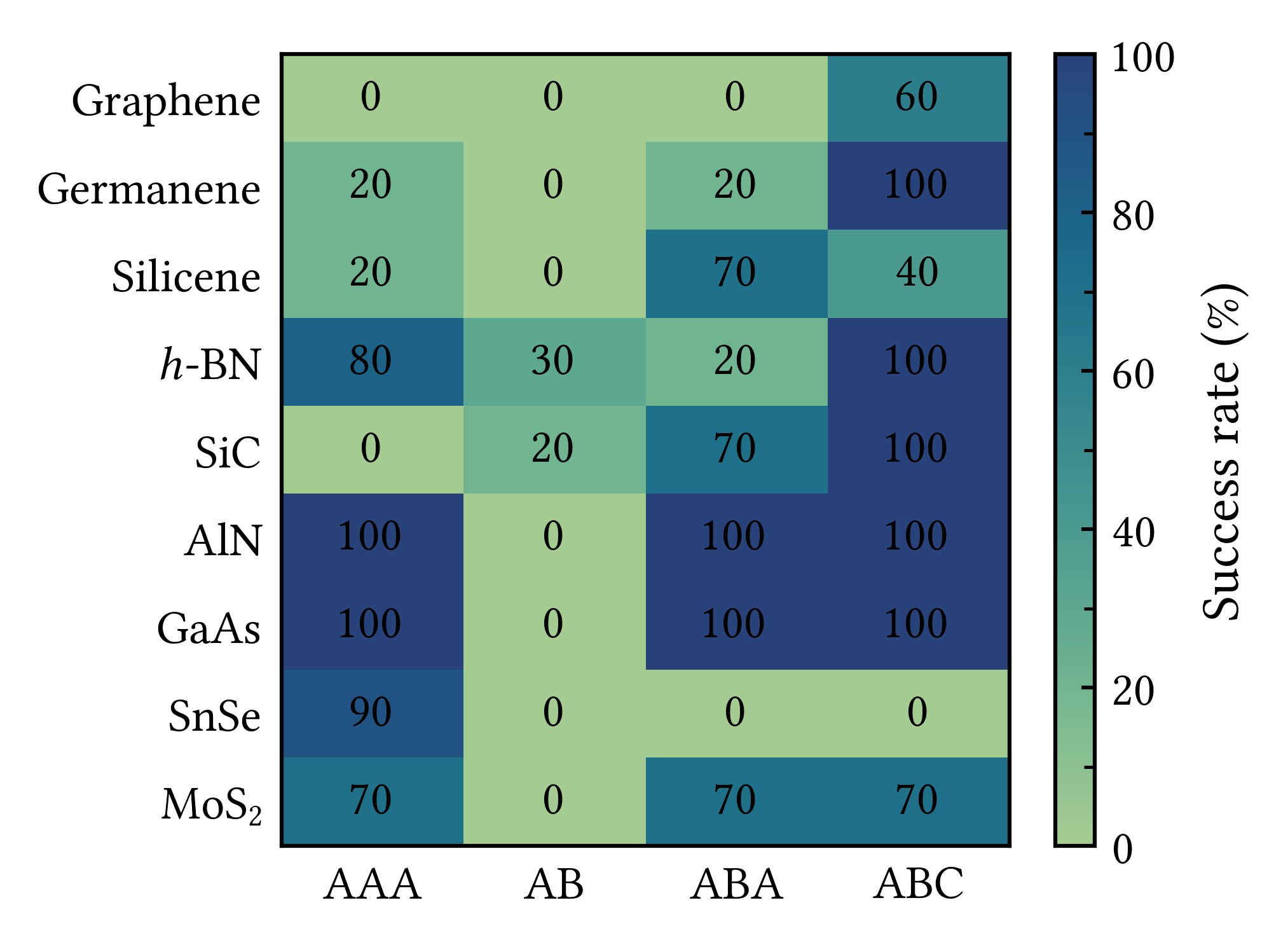}
    \caption{Success rate for each 2D precursor and initial stacking configuration. The success rate corresponds to the percentage of investigated biaxial strain conditions that resulted in an identified match in the Materials Project database.}
    \label{fig:success_cases_heatmap}
\end{figure}

To further quantify the influence of the initial stacking arrangement, \autoref{fig:success_cases_heatmap} presents the success rate for each precursor and stacking configuration. Here, the success rate is defined as the fraction of investigated precursor-strain combinations within a given stacking arrangement that resulted in an identified MP match. Among the four stacking configurations, ABC exhibits the highest overall success rate, reaching 74\% of the investigated cases. AAA follows with 53\%, while ABA and AB exhibit lower values of 50\% and 6\%, respectively. The precursor coverage provides an additional perspective on these results. The ABC configuration yielded at least one successful match for 8 of the 9 investigated precursors (89\% coverage). In comparison, successful matches were obtained for 7 of the 9 precursors with AAA and ABA stacking (78\%), and only 2 with AB stacking (22\%). These results indicate that ABC stacking provides the broadest coverage among the investigated configurations, suggesting that it offers a more versatile initial arrangement for recovering structures with known MP counterparts. The relatively high performance of AAA also indicates that configurations with equivalent lateral alignment can provide effective starting points for compression-induced transformations. In contrast, the lower success rate and precursor coverage observed for AB suggest that this arrangement is less consistently favorable under the conditions explored. These trends should, however, be interpreted within the scope of the investigated precursors and computational parameters. The observed ranking does not establish a universal preference for a particular stacking arrangement, since the transformation pathways may also depend on the chemical composition, precursor symmetry, interlayer interactions, and applied strain. Nevertheless, these results provide a useful indication of how the initial stacking geometry influences the likelihood of recovering known 3D structures. They also support the use of multiple stacking configurations as an effective strategy for screening possible transformation pathways.

\begin{figure}[h!]
    \centering
    \includegraphics[width=1.0\linewidth]{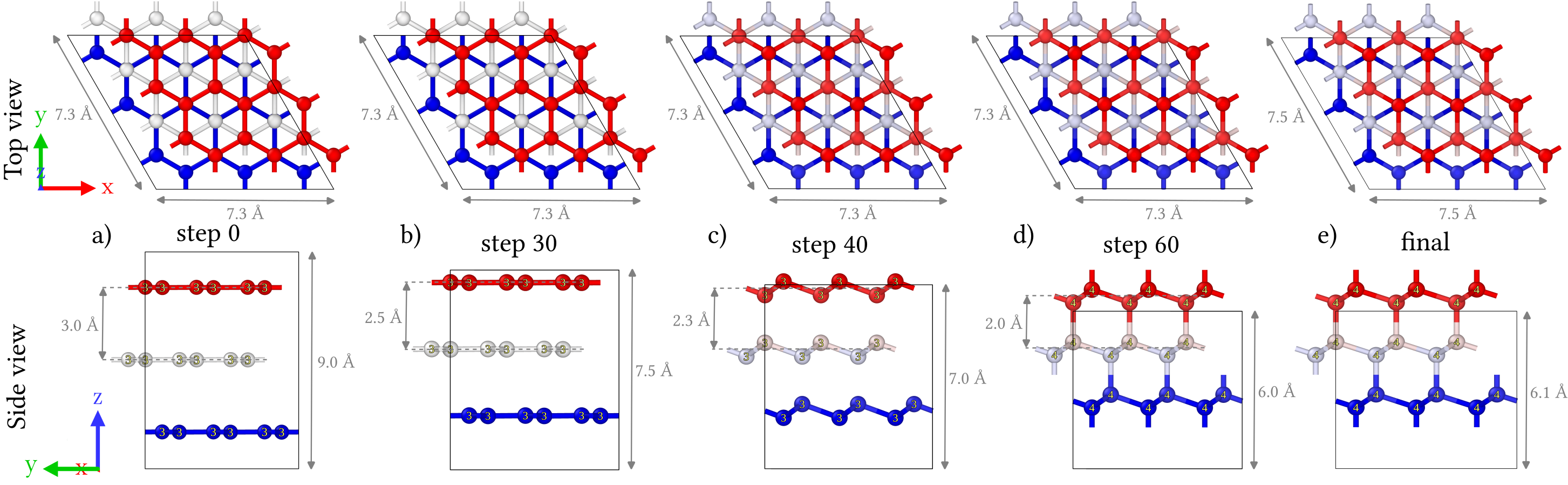}
    \caption{Representative snapshots illustrating the compression-induced transformation of stacked graphene into a diamond-like structure using the 2DTo3D workflow. (a) Initial ABC-stacked configuration after the application of \qty{1}{\percent} biaxial strain. (b,c) Intermediate structures during progressive out-of-plane compression, showing the reduction of the interlayer separation and the onset of atomic rearrangements. (d) Configuration in which new interlayer contacts satisfy the geometric bond-detection criterion used by the automatic compression mode. (e) Final structure after full relaxation of atomic positions and lattice vectors. Atomic labels indicate the coordination number of each carbon atom.}
    \label{fig:compression_snapshots}
\end{figure}

To illustrate the structural evolution captured by the \texttt{workflow}, \autoref{fig:compression_snapshots} presents representative snapshots of the transformation of stacked graphene into a diamond-like structure using ABC stacking and an initial biaxial strain of 1\%. The complete transformation sequence is provided as a video in the \href{https://pubs.acs.org/doi/suppl/}{Supporting Information}. The sequence begins with the stacked configuration after the application of in-plane strain and follows the system through successive out-of-plane compression and relaxation steps. As the compression proceeds, the interlayer separation decreases, bringing neighboring layers progressively closer and promoting the formation of new interlayer contacts. The intermediate configurations illustrate the onset of structural rearrangements and the development of interlayer connectivity. In particular, the configuration shown in panel (d) satisfies the geometric criterion used by the automatic compression mode to identify new persistent interlayer bonds. This criterion is based on interatomic distances and bond orientation, and therefore provides a geometric indication of the formation of new connections rather than direct evidence of covalent bonding. The final structure, shown in panel (e), is obtained after full relaxation of the atomic positions and lattice vectors. The persistence of the newly formed connections after this relaxation, together with the change in atomic coordination from threefold to fourfold, supports the formation of a 3D covalent phase. This sequence illustrates the central mechanism underlying the 2DTo3D workflow: the progressive reduction of the interlayer distance promotes atomic rearrangements and the formation of new connections between initially separated 2D layers. The subsequent final relaxation assesses whether these connections are preserved once the imposed compression is released. In this graphene example, the resulting fourfold coordination is retained, leading to a diamond-like structure.

\begin{figure}[h!]
	\centering
	\includegraphics[width=0.5\linewidth]{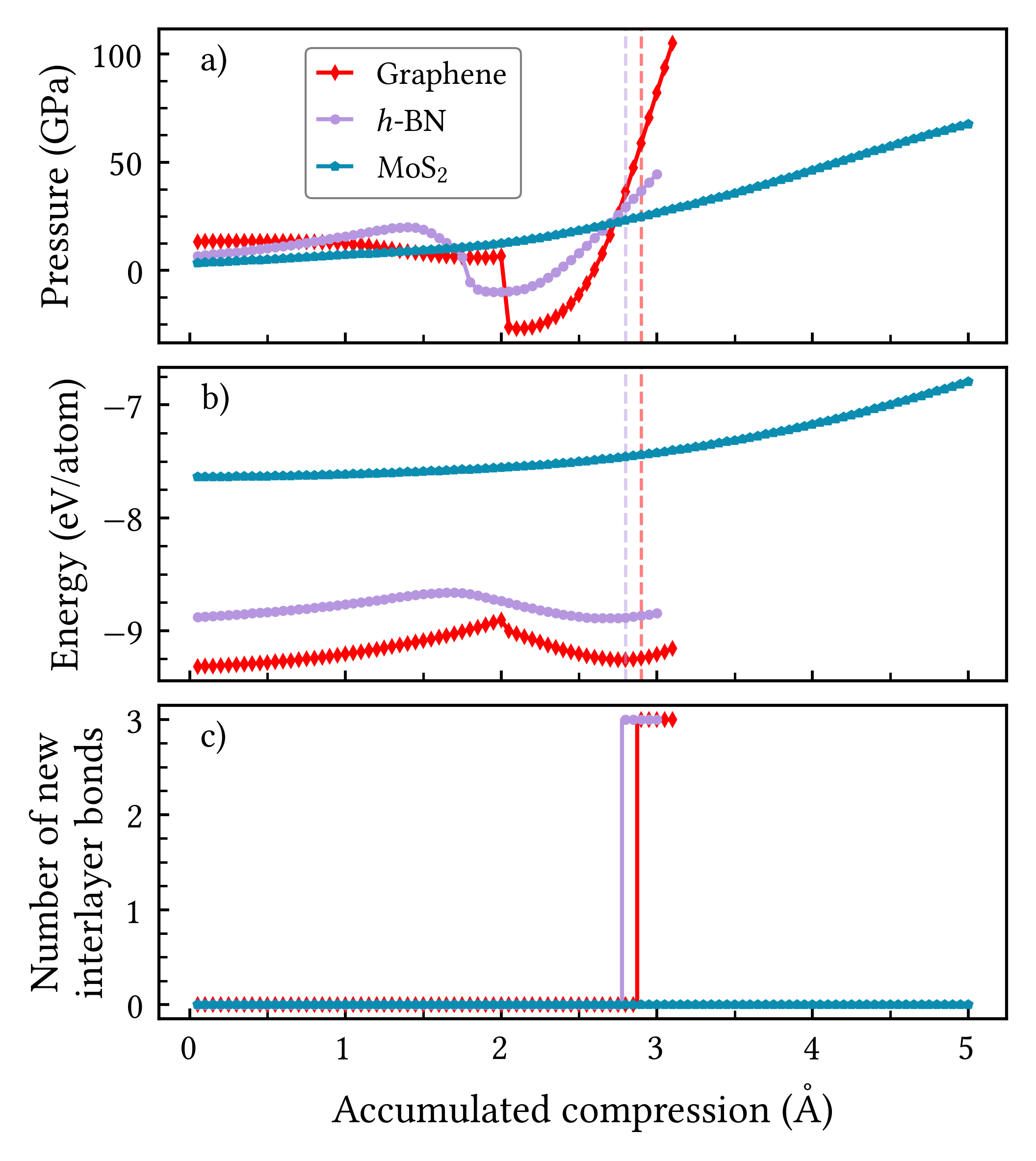}
    \caption{Evolution of (a) pressure, (b) energy per atom, and (c) number of newly formed interlayer bonds as a function of accumulated out-of-plane compression for graphene, $h$-BN, and \ce{MoS2}. All structures were generated using ABC stacking and an initial biaxial strain of 1\%. Each data point represents a relaxed configuration obtained after a compression step. Vertical dashed lines indicate the onset of new interlayer bond formation in graphene and $h$-BN.}
	\label{fig:compression_comparison}
\end{figure}

\autoref{fig:compression_comparison} compares the pressure, energy per atom, and formation of new interlayer bonds as a function of accumulated out-of-plane compression for graphene, $h$-BN, and \ce{MoS2}, selected as representative cases. The investigated configurations correspond to ABC stacking with an initial biaxial strain of 1\%. Each data point represents the final value of the corresponding quantity after a compression step followed by structural relaxation. Accordingly, the first point corresponds to the relaxed structure after applying the initial biaxial strain, whereas subsequent points represent the relaxed configurations obtained at progressively larger out-of-plane compressions. The final points correspond to the configurations at which the workflow stopping criteria are satisfied. The three systems exhibit markedly different responses to compression, highlighting the influence of their chemical bonding characteristics on the formation of 3D configurations.

For graphene, the pressure initially remains relatively stable, with a slight decrease as compression progresses. At approximately \qty{2}{\angstrom}, a pronounced pressure drop occurs, reaching negative values of approximately \qty{-28}{\GPa}. This behavior is accompanied by a change in the energy profile, suggesting a structural rearrangement during compression. Upon further compression, the pressure increases rapidly, indicating a strong resistance to additional volume reduction. At approximately \qty{2.9}{\angstrom}, the number of new interlayer bonds increases abruptly from zero to three, marking the onset of covalent interlayer connectivity. This transition occurs close to the region where the pressure rises sharply, indicating that the formation of new bonds is associated with a substantial change in the mechanical response of the system.

A similar transformation is observed for $h$-BN, although with some differences in its compression response. The pressure initially increases, reaching approximately \qty{20}{\GPa}, before decreasing to negative values around \qty{2}{\angstrom}. Subsequently, the pressure rises progressively, and the formation of three new interlayer bonds is detected at approximately \qty{2.8}{\angstrom}. Notably, this transition occurs at a slightly lower accumulated compression than in graphene, as indicated by the vertical dashed lines. The energy profile also exhibits nonmonotonic behavior, with an initial increase followed by a decrease and subsequent stabilization. These variations suggest that the structural evolution involves intermediate atomic rearrangements before the formation of new covalent connections.

In contrast, \ce{MoS2} exhibits a substantially different behavior. Its pressure increases continuously throughout the investigated compression range, reaching approximately \qty{68}{\GPa} at \qty{5}{\angstrom}. Unlike graphene and $h$-BN, however, no new interlayer bonds are detected, even under the largest applied compression. The energy per atom also increases monotonically, without the pronounced variations observed in the other systems. This behavior indicates that the applied compression does not induce the same type of covalent interlayer reconstruction observed in the other two cases. Instead, the system exhibits a progressive increase in mechanical resistance without developing new interlayer connectivity within the investigated range. In this case, the workflow terminates upon reaching the predefined maximum accumulated compression, rather than detecting the formation of new interlayer bonds.

Overall, these results demonstrate that compression-induced 3D reconstruction is strongly dependent on the chemical nature of the precursor material. While graphene and $h$-BN undergo abrupt structural transformations associated with the formation of new interlayer bonds, \ce{MoS2} maintains its layered bonding configuration throughout the investigated compression range. The simultaneous analysis of pressure, energy, and interlayer bond formation therefore provides complementary indicators for identifying structural transformations and distinguishing precursors with different tendencies toward compression-induced reconstruction.

Importantly, the energy profiles shown here should not be interpreted as continuous potential-energy pathways or minimum-energy paths connecting the initial and final structures. Instead, they represent the energies of sequentially generated, independently relaxed configurations along the prescribed compression protocol. Consequently, these profiles describe the energetic evolution of the structures obtained by the workflow but do not provide information about the energy barriers or kinetic mechanisms associated with the transformations.

\subsection{3D Candidates Identified through Literature Matching}

Beyond the structures successfully matched with entries in the MP database, the workflow also generated apparently covalent 3D carbon phases for which no structural match was identified. To further investigate these candidates, we conducted an independent literature search based on their crystallographic features, particularly space groups and lattice parameters, to identify potential corresponding structures. This search revealed close structural correspondences with previously proposed carbon allotropes. Their crystallographic structures were retrieved from the corresponding publications and compared with the generated candidates using the \texttt{compare} functionality. In addition to the crystallographic comparison, the atomic arrangements were visually inspected to assess whether the generated candidates reproduced the structural features of the literature models. The results of these comparisons are summarized in \autoref{tab:unmatched_structures}, which reports the stacking configuration, biaxial strain, lattice parameters, lattice angles, space groups, and number of atoms per unit cell ($N_\mathrm{at}$) for both the generated candidates and their corresponding literature matches.

For the biphenylene network (BPN) precursor, the AAA stacking configuration with 10\% biaxial strain produced a 3D structure that closely matches the theoretically proposed D-carbon allotrope~\cite{Fan2018dcarbon}. In the case of the graphenylene network (GPN), the ABC stacking configuration with 1\% biaxial strain yielded a structure corresponding to bcc-\ce{C6}~\cite{Ribeiro2006hypothetical}, consistent with the findings reported in Ref.~\cite{Tromer2024transforming}. Finally, compression of penta-graphene (PG) using AB stacking and biaxial strains ranging from 1\% to 6\%, as well as 9\% and 10\%, resulted in structures matching the previously proposed unj-\ce{C6}, also known as a chiral framework structure~\cite{Pickard2010hypothetical}. The structural agreement is particularly notable in all three cases, with the generated candidates exhibiting the same space group and number of atoms per unit cell as their respective literature matches, while the deviations in lattice parameters and angles remain below 1\%. These results indicate that the workflow can reproduce structural motifs associated with previously proposed theoretical allotropes that were not identified through the MP-based comparison.

\begin{table}[h!]
\centering
\caption{Crystallographic comparison between the 3D candidates generated by the workflow and their corresponding matches identified in the literature. The stacking configurations and biaxial strains leading to each candidate are also indicated.}
\label{tab:unmatched_structures}
\resizebox{\linewidth}{!}{
\begin{tabular}{lcccccccccc}
\toprule
Structure & Stacking & Strain (\%) & $a$ (\unit{\angstrom}) & $b$ (\unit{\angstrom}) & $c$ (\unit{\angstrom}) & $\alpha$ (\unit{\degree}) & $\beta$ (\unit{\degree}) & $\gamma$ (\unit{\degree}) & Space group & $N_\mathrm{at}$ \\
\midrule
BPN-derived         & AAA   & 10    & 2.53  & 3.88  & 3.81  & 90    & 90    & 90    & $Pmma$ (51) & 6 \\
D-carbon~\cite{Fan2018dcarbon}            & --    & --    & 2.52  & 3.91  & 3.81  & 90    & 90    & 90    & $Pmma$ (51) & 6 \\
GPN-derived         & ABC   & 1     & 3.80  & 3.80  & 3.80  & 109.47    & 109.47 & 109.47 & $Im\bar{3}m$ (229) & 6 \\
bcc-\ce{C6}~\cite{Ribeiro2006hypothetical}         & --    & --    & 3.80  & 3.80  & 3.80  & 109.47    & 109.47 & 109.47 & $Im\bar{3}m$ (229) & 6 \\
PG-derived          & AB & 1--6, 9--10 & 3.55 & 3.55 & 3.35 & 90 & 90 & 120 & $P6_{1}22$ (178) & 6 \\
unj-\ce{C6}~\cite{Pickard2010hypothetical}         & -- & -- & 3.56 & 3.56 & 3.37 & 90 & 90 & 120 & $P6_{1}22$ (178) & 6 \\
\bottomrule
\end{tabular}
}
\end{table}

\begin{figure}[h!]
    \centering
    \includegraphics[width=0.8\linewidth]{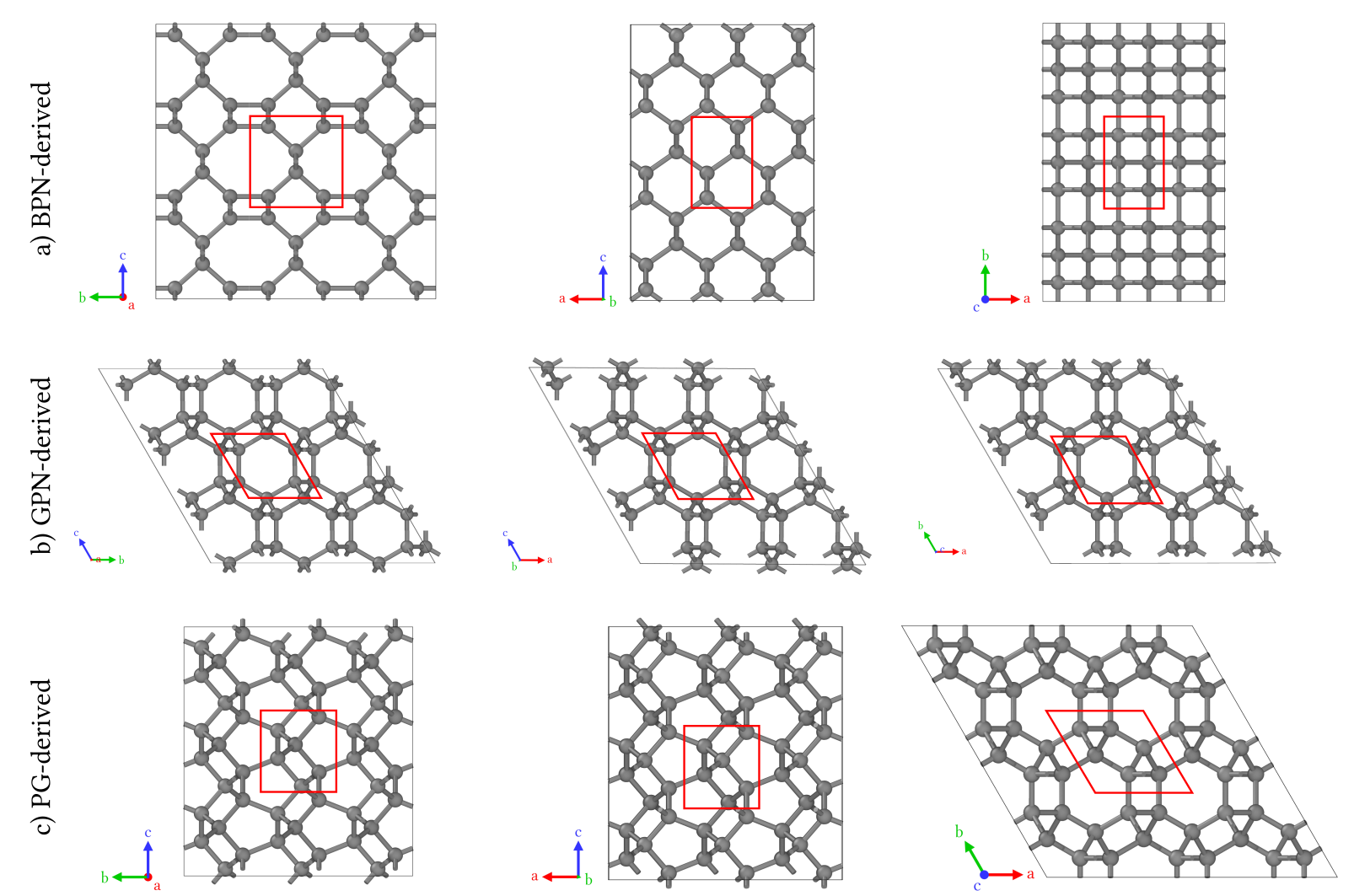}
    \caption{Crystallographic representations of the 3D candidates generated from (a) biphenylene network, (b) graphenylene network, and (c) penta-grapehene precursors. For each structure, projections of the corresponding supercell along the [001], [010], and [100] crystallographic directions are shown. The red boxes indicate the primitive unit cells.}
    \label{fig:unmatched_structures}
\end{figure}

Representative crystallographic views of the generated structures are presented in \autoref{fig:unmatched_structures}. The projections along the three crystallographic directions reveal interconnected 3D atomic networks, in contrast to the layered arrangements of the original 2D precursors. The geometric connectivity and short interlayer distances are consistent with the formation of covalent connections between the initially separated layers. However, geometric criteria alone cannot unambiguously establish the chemical nature of these interactions. Further electronic-structure analyses, such as the electron localization function (ELF), would be required to confirm the covalent character of the newly formed connections.

Notably, these 3D reference allotropes were originally proposed through theoretical approaches that differ from the stacking and compression strategy employed herein. Although the specific pathways leading to their formation were not clearly established in the corresponding reports, our results suggest that similar structures can emerge from the progressive compression of stacked 2D precursors. This finding is particularly interesting in light of the experimental realization of monolayer BPN~\cite{Fan2021biphenylene} and multilayered GPN crystals~\cite{Du2017anew}, which establishes the feasibility of obtaining the corresponding planar configurations. Their conversion into 3D networks under pressure therefore represents a possibility worth exploring, although such transformations remain to be experimentally demonstrated. In this context, the present results provide a starting point for investigating potential synthesis routes to theoretically proposed 3D carbon allotropes using experimentally accessible 2D materials.

Overall, these results complement the recovery of known 3D structures discussed previously. While the MP-based analysis demonstrates the ability of the workflow to reproduce known 3D phases from 2D precursors, the present cases illustrate its potential to generate covalent 3D carbon networks that are not directly matched to MP entries but exhibit structural similarities to previously proposed carbon allotropes. More broadly, these findings highlight the potential of 2DTo3D as a computational tool for exploring 2D precursors and identifying candidate structures and possible transformation pathways toward 3D materials.

\section{Conclusions}

We have presented 2DTo3D, an open-source Python package for exploring compression-induced transformations from layered 2D materials into 3D networks. By combining structure preparation, atomistic simulations based on universal machine-learning interatomic potentials, and crystallographic analysis, the package provides a flexible and computationally efficient workflow with reduced manual intervention. Validation across diverse 2D precursors demonstrated the recovery of known crystalline phases, including 3D covalent and layered materials, as well as the generation of candidate carbon systems resembling previously proposed allotropes. The recovered lattices also showed generally good agreement with their Materials Project references. The results highlighted the influence of stacking arrangements and in-plane strain on the resulting configurations, with ABC stacking providing the broadest coverage of precursors yielding known counterparts. The preservation of the layered character in systems such as \ce{MoS2} further demonstrated that the workflow does not impose the formation of 3D covalent networks, allowing different structural outcomes to emerge naturally from the simulations. The generated architectures should be regarded as candidates rather than confirmed stable structures, requiring further assessment through more comprehensive computational methods. Beyond exploring 3D phases derived from 2D precursors, 2DTo3D may also help identify potential 2D precursors for target 3D systems, supporting computational materials discovery and the exploration of possible synthesis pathways. Future developments could focus on integrating additional universal machine-learning interatomic potentials, expanding the available stacking arrangements, improving the identification of interlayer bonding events, and incorporating more extensive stability assessments.

\section{Code Availability}

The source code and instructions for installation and use of 2DTo3D, distributed as \texttt{twod2threed}, are publicly available on GitHub at \url{https://github.com/jdelima96/twod2threed}.

\section{Data Availability}

The data generated and/or analyzed during the current study are available from the corresponding author on reasonable request.

\begin{suppinfo}

Compression-induced transformation of graphene into a diamond-like structure. The video shows the structural evolution corresponding to the snapshots presented in the main text.

\end{suppinfo}

\section*{Author Contributions}

J.L.: Writing - original draft, Writing - review and editing, Conceptualization, Methodology, Formal analysis, Investigation, Data curation, Visualization, Software. R.M.T.: Conceptualization, Methodology, Validation. C.F.W.: Conceptualization, Methodology, Validation, Resources, Supervision, Funding acquisition. All authors have reviewed and approved the final version of the manuscript.

\section*{Acknowledgements}

The authors acknowledge the Department of Physics at the Federal University of Paraná (UFPR) for providing access to the Hoggar cluster and the computational resources used in this work. J.L. and C.F.W. further thank financial support from Coordination for the Improvement of Higher Education Personnel (CAPES). R.M.T. acknowledges CNPq for a Research Productivity Fellowship (grant no. 307371/2025-5) and 444069/2024-0 CNPq. During the preparation of this manuscript, the authors used OpenAI's ChatGPT (GPT-6) to assist with language refinement and text organization. All AI-assisted suggestions were reviewed and edited by the authors, who take full responsibility for the final manuscript content.
%\pagebreak

%%%%%%%%%%%%%%%%%%%%%%%%%%%%%%%%%%%%%%%%%%%%%%%%%%%%%%%%%%%%%%%%%%%%%
%% The same is true for Supporting Information, which should use the
%% suppinfo environment.
%%%%%%%%%%%%%%%%%%%%%%%%%%%%%%%%%%%%%%%%%%%%%%%%%%%%%%%%%%%%%%%%%%%%%

%%%%%%%%%%%%%%%%%%%%%%%%%%%%%%%%%%%%%%%%%%%%%%%%%%%%%%%%%%%%%%%%%%%%%
%% The appropriate \bibliography command should be placed here.
%% Notice that the class file automatically sets \bibliographystyle
%% and also names the section correctly.
%%%%%%%%%%%%%%%%%%%%%%%%%%%%%%%%%%%%%%%%%%%%%%%%%%%%%%%%%%%%%%%%%%%%%
%\pagebreak
\bibliography{manuscript}

@article{Bhimanapati2015recente,
  title = {Recent Advances in Two-Dimensional Materials beyond Graphene},
  volume = {9},
  ISSN = {1936-086X},
  url = {http://dx.doi.org/10.1021/acsnano.5b05556},
  DOI = {10.1021/acsnano.5b05556},
  number = {12},
  journal = {ACS Nano},
  publisher = {American Chemical Society (ACS)},
  author = {Bhimanapati,  Ganesh R. and Lin,  Zhong and Meunier,  Vincent and Jung,  Yeonwoong and Cha,  Judy and Das,  Saptarshi and Xiao,  Di and Son,  Youngwoo and Strano,  Michael S. and Cooper,  Valentino R. and Liang,  Liangbo and Louie,  Steven G. and Ringe,  Emilie and Zhou,  Wu and Kim,  Steve S. and Naik,  Rajesh R. and Sumpter,  Bobby G. and Terrones,  Humberto and Xia,  Fengnian and Wang,  Yeliang and Zhu,  Jun and Akinwande,  Deji and Alem,  Nasim and Schuller,  Jon A. and Schaak,  Raymond E. and Terrones,  Mauricio and Robinson,  Joshua A.},
  year = {2015},
  pages = {11509–11539}
}

@article{Fiori2014electronics,
  title = {Electronics based on two-dimensional materials},
  volume = {9},
  ISSN = {1748-3395},
  url = {http://dx.doi.org/10.1038/nnano.2014.207},
  DOI = {10.1038/nnano.2014.207},
  number = {10},
  journal = {Nature Nanotechnology},
  publisher = {Springer Science and Business Media LLC},
  author = {Fiori,  Gianluca and Bonaccorso,  Francesco and Iannaccone,  Giuseppe and Palacios,  Tomás and Neumaier,  Daniel and Seabaugh,  Alan and Banerjee,  Sanjay K. and Colombo,  Luigi},
  year = {2014},
  pages = {768–779}
}

@article{CastroNeto2009thelectronic,
  title = {The electronic properties of graphene},
  volume = {81},
  ISSN = {1539-0756},
  url = {http://dx.doi.org/10.1103/RevModPhys.81.109},
  DOI = {10.1103/revmodphys.81.109},
  number = {1},
  journal = {Reviews of Modern Physics},
  publisher = {American Physical Society (APS)},
  author = {Castro Neto,  A. H. and Guinea,  F. and Peres,  N. M. R. and Novoselov,  K. S. and Geim,  A. K.},
  year = {2009},
  pages = {109–162}
}

@article{Akinwande2017areview,
  title = {A review on mechanics and mechanical properties of 2D materials--Graphene and beyond},
  volume = {13},
  ISSN = {2352-4316},
  url = {http://dx.doi.org/10.1016/j.eml.2017.01.008},
  DOI = {10.1016/j.eml.2017.01.008},
  journal = {Extreme Mechanics Letters},
  publisher = {Elsevier BV},
  author = {Akinwande,  Deji and Brennan,  Christopher J. and Bunch,  J. Scott and Egberts,  Philip and Felts,  Jonathan R. and Gao,  Huajian and Huang,  Rui and Kim,  Joon-Seok and Li,  Teng and Li,  Yao and Liechti,  Kenneth M. and Lu,  Nanshu and Park,  Harold S. and Reed,  Evan J. and Wang,  Peng and Yakobson,  Boris I. and Zhang,  Teng and Zhang,  Yong-Wei and Zhou,  Yao and Zhu,  Yong},
  year = {2017},
  pages = {42–77}
}

@article{Wang2012electronics,
  title = {Electronics and optoelectronics of two-dimensional transition metal dichalcogenides},
  volume = {7},
  ISSN = {1748-3395},
  url = {http://dx.doi.org/10.1038/nnano.2012.193},
  DOI = {10.1038/nnano.2012.193},
  number = {11},
  journal = {Nature Nanotechnology},
  publisher = {Springer Science and Business Media LLC},
  author = {Wang,  Qing Hua and Kalantar-Zadeh,  Kourosh and Kis,  Andras and Coleman,  Jonathan N. and Strano,  Michael S.},
  year = {2012},
  pages = {699–712}
}

@article{Novoselov2004electric,
  title = {Electric Field Effect in Atomically Thin Carbon Films},
  volume = {306},
  ISSN = {1095-9203},
  url = {http://dx.doi.org/10.1126/science.1102896},
  DOI = {10.1126/science.1102896},
  number = {5696},
  journal = {Science},
  publisher = {American Association for the Advancement of Science (AAAS)},
  author = {Novoselov,  K. S. and Geim,  A. K. and Morozov,  S. V. and Jiang,  D. and Zhang,  Y. and Dubonos,  S. V. and Grigorieva,  I. V. and Firsov,  A. A.},
  year = {2004},
  pages = {666–669}
}

@article{Anichini2018chemical,
  title = {Chemical sensing with 2D materials},
  volume = {47},
  ISSN = {1460-4744},
  url = {http://dx.doi.org/10.1039/c8cs00417j},
  DOI = {10.1039/c8cs00417j},
  number = {13},
  journal = {Chemical Society Reviews},
  publisher = {Royal Society of Chemistry (RSC)},
  author = {Anichini,  Cosimo and Czepa,  Włodzimierz and Pakulski,  Dawid and Aliprandi,  Alessandro and Ciesielski,  Artur and Samorì,  Paolo},
  year = {2018},
  pages = {4860–4908}
}

@article{Seh2017combining,
  title = {Combining theory and experiment in electrocatalysis: Insights into materials design},
  volume = {355},
  ISSN = {1095-9203},
  url = {http://dx.doi.org/10.1126/science.aad4998},
  DOI = {10.1126/science.aad4998},
  number = {6321},
  journal = {Science},
  publisher = {American Association for the Advancement of Science (AAAS)},
  author = {Seh,  Zhi Wei and Kibsgaard,  Jakob and Dickens,  Colin F. and Chorkendorff,  Ib and Nørskov,  Jens K. and Jaramillo,  Thomas F.},
  year = {2017}
}

@article{Li2022two,
  title = {Two-dimensional materials for electrocatalysis and energy storage applications},
  volume = {9},
  ISSN = {2052-1553},
  url = {http://dx.doi.org/10.1039/d2qi01911f},
  DOI = {10.1039/d2qi01911f},
  number = {23},
  journal = {Inorganic Chemistry Frontiers},
  publisher = {Royal Society of Chemistry (RSC)},
  author = {Li,  Tingting and Jing,  Tianyun and Rao,  Dewei and Mourdikoudis,  Stefanos and Zuo,  Yunpeng and Wang,  Mengye},
  year = {2022},
  pages = {6008–6046}
}

@article{Mounet2018two,
  title = {Two-dimensional materials from high-throughput computational exfoliation of experimentally known compounds},
  volume = {13},
  ISSN = {1748-3395},
  url = {http://dx.doi.org/10.1038/s41565-017-0035-5},
  DOI = {10.1038/s41565-017-0035-5},
  number = {3},
  journal = {Nature Nanotechnology},
  publisher = {Springer Science and Business Media LLC},
  author = {Mounet,  Nicolas and Gibertini,  Marco and Schwaller,  Philippe and Campi,  Davide and Merkys,  Andrius and Marrazzo,  Antimo and Sohier,  Thibault and Castelli,  Ivano Eligio and Cepellotti,  Andrea and Pizzi,  Giovanni and Marzari,  Nicola},
  year = {2018},
  pages = {246–252}
}

@article{Haastrup2018thecomputational,
  title = {The Computational 2D Materials Database: high-throughput modeling and discovery of atomically thin crystals},
  volume = {5},
  ISSN = {2053-1583},
  url = {http://dx.doi.org/10.1088/2053-1583/aacfc1},
  DOI = {10.1088/2053-1583/aacfc1},
  number = {4},
  journal = {2D Materials},
  publisher = {IOP Publishing},
  author = {Haastrup,  Sten and Strange,  Mikkel and Pandey,  Mohnish and Deilmann,  Thorsten and Schmidt,  Per S and Hinsche,  Nicki F and Gjerding,  Morten N and Torelli,  Daniele and Larsen,  Peter M and Riis-Jensen,  Anders C and Gath,  Jakob and Jacobsen,  Karsten W and Jørgen Mortensen,  Jens and Olsen,  Thomas and Thygesen,  Kristian S},
  year = {2018},
  pages = {042002}
}

@article{Momeni2020multiscale,
  title = {Multiscale computational understanding and growth of 2D materials: a review},
  volume = {6},
  ISSN = {2057-3960},
  url = {http://dx.doi.org/10.1038/s41524-020-0280-2},
  DOI = {10.1038/s41524-020-0280-2},
  number = {1},
  journal = {npj Computational Materials},
  publisher = {Springer Science and Business Media LLC},
  author = {Momeni,  Kasra and Ji,  Yanzhou and Wang,  Yuanxi and Paul,  Shiddartha and Neshani,  Sara and Yilmaz,  Dundar E. and Shin,  Yun Kyung and Zhang,  Difan and Jiang,  Jin-Wu and Park,  Harold S. and Sinnott,  Susan and van Duin,  Adri and Crespi,  Vincent and Chen,  Long-Qing},
  year = {2020}
}

@article{Cao2018correlated,
  title = {Correlated insulator behaviour at half-filling in magic-angle graphene superlattices},
  volume = {556},
  ISSN = {1476-4687},
  url = {http://dx.doi.org/10.1038/nature26154},
  DOI = {10.1038/nature26154},
  number = {7699},
  journal = {Nature},
  publisher = {Springer Science and Business Media LLC},
  author = {Cao,  Yuan and Fatemi,  Valla and Demir,  Ahmet and Fang,  Shiang and Tomarken,  Spencer L. and Luo,  Jason Y. and Sanchez-Yamagishi,  Javier D. and Watanabe,  Kenji and Taniguchi,  Takashi and Kaxiras,  Efthimios and Ashoori,  Ray C. and Jarillo-Herrero,  Pablo},
  year = {2018},
  pages = {80–84}
}

@article{Cao2018unconventional,
  title = {Unconventional superconductivity in magic-angle graphene superlattices},
  volume = {556},
  ISSN = {1476-4687},
  url = {http://dx.doi.org/10.1038/nature26160},
  DOI = {10.1038/nature26160},
  number = {7699},
  journal = {Nature},
  publisher = {Springer Science and Business Media LLC},
  author = {Cao,  Yuan and Fatemi,  Valla and Fang,  Shiang and Watanabe,  Kenji and Taniguchi,  Takashi and Kaxiras,  Efthimios and Jarillo-Herrero,  Pablo},
  year = {2018},
  month = Mar,
  pages = {43–50}
}

@article{Wen2010exploring,
  title = {Exploring Group 14 Structures: 1D to 2D to 3D},
  volume = {16},
  ISSN = {1521-3765},
  url = {http://dx.doi.org/10.1002/chem.200903128},
  DOI = {10.1002/chem.200903128},
  number = {22},
  journal = {Chemistry – A European Journal},
  publisher = {Wiley},
  author = {Wen,  Xiao‐Dong and Cahill,  Thomas J. and Hoffmann,  Roald},
  year = {2010},
  pages = {6555–6566}
}

@article{Fox2023stacking,
  title = {Stacking Order Engineering of Two-Dimensional Materials and Device Applications},
  volume = {124},
  ISSN = {1520-6890},
  url = {http://dx.doi.org/10.1021/acs.chemrev.3c00618},
  DOI = {10.1021/acs.chemrev.3c00618},
  number = {4},
  journal = {Chemical Reviews},
  publisher = {American Chemical Society (ACS)},
  author = {Fox,  Carter and Mao,  Yulu and Zhang,  Xiang and Wang,  Ying and Xiao,  Jun},
  year = {2023},
  pages = {1862–1898}
}

@article{Guo2020stacking,
  title = {Stacking of 2D Materials},
  volume = {31},
  ISSN = {1616-3028},
  url = {http://dx.doi.org/10.1002/adfm.202007810},
  DOI = {10.1002/adfm.202007810},
  number = {4},
  journal = {Advanced Functional Materials},
  publisher = {Wiley},
  author = {Guo,  Hao‐Wei and Hu,  Zhen and Liu,  Zhi‐Bo and Tian,  Jian‐Guo},
  year = {2020}
}

@article{Huang2025understanding,
  title = {Understanding the deformability of 2D van der Waals materials from the perspective of chemical bonds},
  volume = {11},
  ISSN = {2057-3960},
  url = {http://dx.doi.org/10.1038/s41524-025-01525-5},
  DOI = {10.1038/s41524-025-01525-5},
  number = {1},
  journal = {npj Computational Materials},
  publisher = {Springer Science and Business Media LLC},
  author = {Huang,  Haoran and Gao,  Zhiqiang and Fu,  Ling and Zhao,  Kunpeng and Zhang,  Jiawei and Wei,  Tian-Ran and Shi,  Xun},
  year = {2025}
}

@article{Wang2024stacking,
  title = {Stacking engineering in layered homostructures: transitioning from 2D to 3D architectures},
  volume = {26},
  ISSN = {1463-9084},
  url = {http://dx.doi.org/10.1039/d3cp04656g},
  DOI = {10.1039/d3cp04656g},
  number = {10},
  journal = {Physical Chemistry Chemical Physics},
  publisher = {Royal Society of Chemistry (RSC)},
  author = {Wang,  Jiamin and Cheng,  Fang and Sun,  Yan and Xu,  Hai and Cao,  Liang},
  year = {2024},
  pages = {7988–8012}
}

@article{Khaliullin2011nucleation,
  title = {Nucleation mechanism for the direct graphite-to-diamond phase transition},
  volume = {10},
  ISSN = {1476-4660},
  url = {http://dx.doi.org/10.1038/nmat3078},
  DOI = {10.1038/nmat3078},
  number = {9},
  journal = {Nature Materials},
  publisher = {Springer Science and Business Media LLC},
  author = {Khaliullin,  Rustam Z. and Eshet,  Hagai and K\"{u}hne,  Thomas D. and Behler,  J\"{o}rg and Parrinello,  Michele},
  year = {2011},
  pages = {693–697}
}

@article{Luo2022coherent,
  title = {Coherent interfaces govern direct transformation from graphite to diamond},
  volume = {607},
  ISSN = {1476-4687},
  url = {http://dx.doi.org/10.1038/s41586-022-04863-2},
  DOI = {10.1038/s41586-022-04863-2},
  number = {7919},
  journal = {Nature},
  publisher = {Springer Science and Business Media LLC},
  author = {Luo,  Kun and Liu,  Bing and Hu,  Wentao and Dong,  Xiao and Wang,  Yanbin and Huang,  Quan and Gao,  Yufei and Sun,  Lei and Zhao,  Zhisheng and Wu,  Yingju and Zhang,  Yang and Ma,  Mengdong and Zhou,  Xiang-Feng and He,  Julong and Yu,  Dongli and Liu,  Zhongyuan and Xu,  Bo and Tian,  Yongjun},
  year = {2022},
  pages = {486–491}
}

@article{Tromer2024transforming,
  title = {Transforming Two-Dimensional Carbon Allotropes into Three-Dimensional Ones through Topological Mapping: The Case of Biphenylene Carbon (Graphenylene)},
  volume = {128},
  ISSN = {1520-5215},
  url = {http://dx.doi.org/10.1021/acs.jpca.4c01339},
  DOI = {10.1021/acs.jpca.4c01339},
  number = {35},
  journal = {The Journal of Physical Chemistry A},
  publisher = {American Chemical Society (ACS)},
  author = {Tromer,  Raphael M. and Felix,  Levi C. and Baughmann,  Ray H. and Galvao,  Douglas S. and Woellner,  Cristiano F.},
  year = {2024},
  pages = {7346–7352}
}

@article{deLima2026computational,
  title = {Computational Design of Three-Dimensional Nitrogenated Holey Graphene Structures with Phase-Dependent Optoelectronic Properties},
  volume = {11},
  ISSN = {2470-1343},
  url = {http://dx.doi.org/10.1021/acsomega.6c07967},
  DOI = {10.1021/acsomega.6c07967},
  number = {39},
  journal = {ACS Omega},
  publisher = {American Chemical Society (ACS)},
  author = {de Lima,  Jhionathan and Tromer,  Raphael M. and Pereira,  Luiz F. C. and Ferreira,  Mauro S. and Woellner,  Cristiano F.},
  year = {2026},
  pages = {60259–60267}
}

@article{Felix20253d,
  title = {3D Carbon Nanostructures Derived from 2D Irida-Graphene: Insights into Structural,  Mechanical,  Electronic,  and Optical Properties},
  volume = {10},
  ISSN = {2470-1343},
  url = {http://dx.doi.org/10.1021/acsomega.5c05013},
  DOI = {10.1021/acsomega.5c05013},
  number = {34},
  journal = {ACS Omega},
  publisher = {American Chemical Society (ACS)},
  author = {Felix,  Isaac M. and de Oliveira,  Raphael B. and Ribeiro,  Luiz A. and Galvão,  Douglas S. and Pereira,  Marcelo L. and Tromer,  Raphael M.},
  year = {2025},
  pages = {38985–38994}
}

@article{Bu2014ametallic,
  title = {A metallic carbon allotrope with superhardness: a first-principles prediction},
  volume = {2},
  ISSN = {2050-7534},
  url = {http://dx.doi.org/10.1039/c3tc32083a},
  DOI = {10.1039/c3tc32083a},
  number = {15},
  journal = {J. Mater. Chem. C},
  publisher = {Royal Society of Chemistry (RSC)},
  author = {Bu,  Hongxia and Zhao,  Mingwen and Dong,  Wenzheng and Lu,  Shuangwen and Wang,  Xiaopeng},
  year = {2014},
  pages = {2751–2757}
}

@article{Jadhav2020transformation,
  title = {Transformation between 2D and 3D Covalent Organic Frameworks via Reversible [2 + 2] Cycloaddition},
  volume = {142},
  ISSN = {1520-5126},
  url = {http://dx.doi.org/10.1021/jacs.0c01990},
  DOI = {10.1021/jacs.0c01990},
  number = {19},
  journal = {Journal of the American Chemical Society},
  publisher = {American Chemical Society (ACS)},
  author = {Jadhav,  Thaksen and Fang,  Yuan and Liu,  Cheng-Hao and Dadvand,  Afshin and Hamzehpoor,  Ehsan and Patterson,  William and Jonderian,  Antranik and Stein,  Robin S. and Perepichka,  Dmitrii F.},
  year = {2020},
  pages = {8862–8870}
}

@article{Wang20242d,
  title = {2D to 3D Reconstruction of Boron-Linked Covalent–Organic Frameworks},
  volume = {146},
  ISSN = {1520-5126},
  url = {http://dx.doi.org/10.1021/jacs.4c02673},
  DOI = {10.1021/jacs.4c02673},
  number = {20},
  journal = {Journal of the American Chemical Society},
  publisher = {American Chemical Society (ACS)},
  author = {Wang,  Xue and Fellowes,  Thomas and Bahri,  Mounib and Qu,  Hang and Li,  Boyu and Niu,  Hongjun and Browning,  Nigel D. and Zhang,  Weiwei and Ward,  John W. and Cooper,  Andrew I.},
  year = {2024},
  pages = {14128–14135}
}

@article{Ding2023extending,
  title = {Extending on-surface synthesis from 2D to 3D by cycloaddition with C60},
  volume = {14},
  ISSN = {2041-1723},
  url = {http://dx.doi.org/10.1038/s41467-023-41913-3},
  DOI = {10.1038/s41467-023-41913-3},
  number = {1},
  journal = {Nature Communications},
  publisher = {Springer Science and Business Media LLC},
  author = {Ding,  Pengcheng and Wang,  Shaoshan and Mattioli,  Cristina and Li,  Zhuo and Shi,  Guoqiang and Sun,  Ye and Gourdon,  André and Kantorovich,  Lev and Besenbacher,  Flemming and Rosei,  Federico and Yu,  Miao},
  year = {2023},
  month = Sept 
}

@article{Stewart1990mopac,
  title = {MOPAC: A semiempirical molecular orbital program},
  volume = {4},
  ISSN = {1573-4951},
  url = {http://dx.doi.org/10.1007/BF00128336},
  DOI = {10.1007/bf00128336},
  number = {1},
  journal = {Journal of Computer-Aided Molecular Design},
  publisher = {Springer Science and Business Media LLC},
  author = {Stewart,  James J. P.},
  year = {1990},
  pages = {1–103}
}

@article{Stewart2012optimization,
  title = {Optimization of parameters for semiempirical methods VI: more modifications to the NDDO approximations and re-optimization of parameters},
  volume = {19},
  ISSN = {0948-5023},
  url = {http://dx.doi.org/10.1007/s00894-012-1667-x},
  DOI = {10.1007/s00894-012-1667-x},
  number = {1},
  journal = {Journal of Molecular Modeling},
  publisher = {Springer Science and Business Media LLC},
  author = {Stewart,  James J. P.},
  year = {2012},
  pages = {1–32}
}

@article{Senftle2016thereax,
  title = {The ReaxFF reactive force-field: development,  applications and future directions},
  volume = {2},
  ISSN = {2057-3960},
  url = {http://dx.doi.org/10.1038/npjcompumats.2015.11},
  DOI = {10.1038/npjcompumats.2015.11},
  number = {1},
  journal = {npj Computational Materials},
  publisher = {Springer Science and Business Media LLC},
  author = {Senftle,  Thomas P and Hong,  Sungwook and Islam,  Md Mahbubul and Kylasa,  Sudhir B and Zheng,  Yuanxia and Shin,  Yun Kyung and Junkermeier,  Chad and Engel-Herbert,  Roman and Janik,  Michael J and Aktulga,  Hasan Metin and Verstraelen,  Toon and Grama,  Ananth and van Duin,  Adri C T},
  year = {2016}
}

@article{Behler2016perspective,
  title = {Perspective: Machine learning potentials for atomistic simulations},
  volume = {145},
  ISSN = {1089-7690},
  url = {http://dx.doi.org/10.1063/1.4966192},
  DOI = {10.1063/1.4966192},
  number = {17},
  journal = {The Journal of Chemical Physics},
  publisher = {AIP Publishing},
  author = {Behler,  J\"{o}rg},
  year = {2016}
}

@article{Butler2018machine,
  title = {Machine learning for molecular and materials science},
  volume = {559},
  ISSN = {1476-4687},
  url = {http://dx.doi.org/10.1038/s41586-018-0337-2},
  DOI = {10.1038/s41586-018-0337-2},
  number = {7715},
  journal = {Nature},
  publisher = {Springer Science and Business Media LLC},
  author = {Butler,  Keith T. and Davies,  Daniel W. and Cartwright,  Hugh and Isayev,  Olexandr and Walsh,  Aron},
  year = {2018},
  pages = {547–555}
}

@article{Chen2022auniversal,
  title = {A universal graph deep learning interatomic potential for the periodic table},
  volume = {2},
  ISSN = {2662-8457},
  url = {http://dx.doi.org/10.1038/s43588-022-00349-3},
  DOI = {10.1038/s43588-022-00349-3},
  number = {11},
  journal = {Nature Computational Science},
  publisher = {Springer Science and Business Media LLC},
  author = {Chen,  Chi and Ong,  Shyue Ping},
  year = {2022},
  pages = {718–728}
}

@article{Batatia2025afoundation,
  title = {A foundation model for atomistic materials chemistry},
  volume = {163},
  ISSN = {1089-7690},
  url = {http://dx.doi.org/10.1063/5.0297006},
  DOI = {10.1063/5.0297006},
  number = {18},
  journal = {The Journal of Chemical Physics},
  publisher = {AIP Publishing},
  author = {Batatia,  Ilyes and Benner,  Philipp and Chiang,  Yuan and Elena,  Alin M. and Kovács,  Dávid P. and Riebesell,  Janosh and Advincula,  Xavier R. and Asta,  Mark and Avaylon,  Matthew and Baldwin,  William J. and Berger,  Fabian and Bernstein,  Noam and Bhowmik,  Arghya and Bigi,  Filippo and Blau,  Samuel M. and Cărare,  Vlad and Ceriotti,  Michele and Chong,  Sanggyu and Darby,  James P. and De,  Sandip and Della Pia,  Flaviano and Deringer,  Volker L. and Elijošius,  Rokas and El-Machachi,  Zakariya and Fako,  Edvin and Falcioni,  Fabio and Ferrari,  Andrea C. and Gardner,  John L. A. and Gawkowski,  Mikołaj J. and Genreith-Schriever,  Annalena and George,  Janine and Goodall,  Rhys E. A. and Grandel,  Jonas and Grey,  Clare P. and Grigorev,  Petr and Han,  Shuang and Handley,  Will and Heenen,  Hendrik H. and Hermansson,  Kersti and Ho,  Cheuk Hin and Hofmann,  Stephan and Holm,  Christian and Jaafar,  Jad and Jakob,  Konstantin S. and Jung,  Hyunwook and Kapil,  Venkat and Kaplan,  Aaron D. and Karimitari,  Nima and Kermode,  James R. and Kourtis,  Panagiotis and Kroupa,  Namu and Kullgren,  Jolla and Kuner,  Matthew C. and Kuryla,  Domantas and Liepuoniute,  Guoda and Lin,  Chen and Margraf,  Johannes T. and Magdău,  Ioan-Bogdan and Michaelides,  Angelos and Moore,  J. Harry and Naik,  Aakash A. and Niblett,  Samuel P. and Norwood,  Sam Walton and O’Neill,  Niamh and Ortner,  Christoph and Persson,  Kristin A. and Reuter,  Karsten and Rosen,  Andrew S. and Rosset,  Louise A. M. and Schaaf,  Lars L. and Schran,  Christoph and Shi,  Benjamin X. and Sivonxay,  Eric and Stenczel,  Tamás K. and Sutton,  Christopher and Svahn,  Viktor and Swinburne,  Thomas D. and Tilly,  Jules and van der Oord,  Cas and Vargas,  Santiago and Varga-Umbrich,  Eszter and Vegge,  Tejs and Vondrák,  Martin and Wang,  Yangshuai and Witt,  William C. and Wolf,  Thomas and Zills,  Fabian and Csányi,  Gábor},
  year = {2025},
}

@article{Deng2023chgnet,
  title = {CHGNet as a pretrained universal neural network potential for charge-informed atomistic modelling},
  volume = {5},
  ISSN = {2522-5839},
  url = {http://dx.doi.org/10.1038/s42256-023-00716-3},
  DOI = {10.1038/s42256-023-00716-3},
  number = {9},
  journal = {Nature Machine Intelligence},
  publisher = {Springer Science and Business Media LLC},
  author = {Deng,  Bowen and Zhong,  Peichen and Jun,  KyuJung and Riebesell,  Janosh and Han,  Kevin and Bartel,  Christopher J. and Ceder,  Gerbrand},
  year = {2023},
  pages = {1031–1041}
}

@article{Loew2025universal,
  title = {Universal machine learning potentials under pressure},
  volume = {9},
  ISSN = {2515-7639},
  url = {http://dx.doi.org/10.1088/2515-7639/ae2ba8},
  DOI = {10.1088/2515-7639/ae2ba8},
  number = {1},
  journal = {Journal of Physics: Materials},
  publisher = {IOP Publishing},
  author = {Loew,  Antoine and Schmidt,  Jonathan and Botti,  Silvana and Marques,  Miguel A L},
  year = {2025},
  pages = {015010}
}

@article{Chen2019graph,
  title = {Graph Networks as a Universal Machine Learning Framework for Molecules and Crystals},
  volume = {31},
  ISSN = {1520-5002},
  url = {http://dx.doi.org/10.1021/acs.chemmater.9b01294},
  DOI = {10.1021/acs.chemmater.9b01294},
  number = {9},
  journal = {Chemistry of Materials},
  publisher = {American Chemical Society (ACS)},
  author = {Chen,  Chi and Ye,  Weike and Zuo,  Yunxing and Zheng,  Chen and Ong,  Shyue Ping},
  year = {2019},
  pages = {3564–3572}
}

@article{Jain2013commentary,
  title = {Commentary: The Materials Project: A materials genome approach to accelerating materials innovation},
  volume = {1},
  ISSN = {2166-532X},
  url = {http://dx.doi.org/10.1063/1.4812323},
  DOI = {10.1063/1.4812323},
  number = {1},
  journal = {APL Materials},
  publisher = {AIP Publishing},
  author = {Jain,  Anubhav and Ong,  Shyue Ping and Hautier,  Geoffroy and Chen,  Wei and Richards,  William Davidson and Dacek,  Stephen and Cholia,  Shreyas and Gunter,  Dan and Skinner,  David and Ceder,  Gerbrand and Persson,  Kristin A.},
  year = {2013}
}

@article{Takamoto2022Towards,
  title = {Towards universal neural network potential for material discovery applicable to arbitrary combination of 45 elements},
  volume = {13},
  ISSN = {2041-1723},
  url = {http://dx.doi.org/10.1038/s41467-022-30687-9},
  DOI = {10.1038/s41467-022-30687-9},
  number = {1},
  journal = {Nature Communications},
  publisher = {Springer Science and Business Media LLC},
  author = {Takamoto,  So and Shinagawa,  Chikashi and Motoki,  Daisuke and Nakago,  Kosuke and Li,  Wenwen and Kurata,  Iori and Watanabe,  Taku and Yayama,  Yoshihiro and Iriguchi,  Hiroki and Asano,  Yusuke and Onodera,  Tasuku and Ishii,  Takafumi and Kudo,  Takao and Ono,  Hideki and Sawada,  Ryohto and Ishitani,  Ryuichiro and Ong,  Marc and Yamaguchi,  Taiki and Kataoka,  Toshiki and Hayashi,  Akihide and Charoenphakdee,  Nontawat and Ibuka,  Takeshi},
  year = {2022}
}

@article{Grimme2010aconsistent,
  title = {A consistent and accurate \textit{ab initio} parametrization of density functional dispersion correction (DFT-D) for the 94 elements H-Pu},
  volume = {132},
  ISSN = {1089-7690},
  url = {http://dx.doi.org/10.1063/1.3382344},
  DOI = {10.1063/1.3382344},
  number = {15},
  journal = {The Journal of Chemical Physics},
  publisher = {AIP Publishing},
  author = {Grimme,  Stefan and Antony,  Jens and Ehrlich,  Stephan and Krieg,  Helge},
  year = {2010}
}

@article{Horton2025accelerated,
  title = {Accelerated data-driven materials science with the Materials Project},
  volume = {24},
  ISSN = {1476-4660},
  url = {http://dx.doi.org/10.1038/s41563-025-02272-0},
  DOI = {10.1038/s41563-025-02272-0},
  number = {10},
  journal = {Nature Materials},
  publisher = {Springer Science and Business Media LLC},
  author = {Horton,  Matthew K. and Huck,  Patrick and Yang,  Ruo Xi and Munro,  Jason M. and Dwaraknath,  Shyam and Ganose,  Alex M. and Kingsbury,  Ryan S. and Wen,  Mingjian and Shen,  Jimmy X. and Mathis,  Tyler S. and Kaplan,  Aaron D. and Berket,  Karlo and Riebesell,  Janosh and George,  Janine and Rosen,  Andrew S. and Spotte-Smith,  Evan W. C. and McDermott,  Matthew J. and Cohen,  Orion A. and Dunn,  Alex and Kuner,  Matthew C. and Rignanese,  Gian-Marco and Petretto,  Guido and Waroquiers,  David and Griffin,  Sinead M. and Neaton,  Jeffrey B. and Chrzan,  Daryl C. and Asta,  Mark and Hautier,  Geoffroy and Cholia,  Shreyas and Ceder,  Gerbrand and Ong,  Shyue Ping and Jain,  Anubhav and Persson,  Kristin A.},
  year = {2025},
  pages = {1522–1532}
}

@article{Ong2015thematerials,
  title = {The Materials Application Programming Interface (API): A simple,  flexible and efficient API for materials data based on REpresentational State Transfer (REST) principles},
  volume = {97},
  ISSN = {0927-0256},
  url = {http://dx.doi.org/10.1016/j.commatsci.2014.10.037},
  DOI = {10.1016/j.commatsci.2014.10.037},
  journal = {Computational Materials Science},
  publisher = {Elsevier BV},
  author = {Ong,  Shyue Ping and Cholia,  Shreyas and Jain,  Anubhav and Brafman,  Miriam and Gunter,  Dan and Ceder,  Gerbrand and Persson,  Kristin A.},
  year = {2015},
  pages = {209–215}
}

@article{HjorthLarsen2017theatomic,
  title = {The atomic simulation environment--a Python library for working with atoms},
  volume = {29},
  ISSN = {1361-648X},
  url = {http://dx.doi.org/10.1088/1361-648X/aa680e},
  DOI = {10.1088/1361-648x/aa680e},
  number = {27},
  journal = {Journal of Physics: Condensed Matter},
  publisher = {IOP Publishing},
  author = {Hjorth Larsen,  Ask and Jørgen Mortensen,  Jens and Blomqvist,  Jakob and Castelli,  Ivano E and Christensen,  Rune and Dułak,  Marcin and Friis,  Jesper and Groves,  Michael N and Hammer,  Bjørk and Hargus,  Cory and Hermes,  Eric D and Jennings,  Paul C and Bjerre Jensen,  Peter and Kermode,  James and Kitchin,  John R and Leonhard Kolsbjerg,  Esben and Kubal,  Joseph and Kaasbjerg,  Kristen and Lysgaard,  Steen and Bergmann Maronsson,  Jón and Maxson,  Tristan and Olsen,  Thomas and Pastewka,  Lars and Peterson,  Andrew and Rostgaard,  Carsten and Schiøtz,  Jakob and Sch\"{u}tt,  Ole and Strange,  Mikkel and Thygesen,  Kristian S and Vegge,  Tejs and Vilhelmsen,  Lasse and Walter,  Michael and Zeng,  Zhenhua and Jacobsen,  Karsten W},
  year = {2017},
  pages = {273002}
}

@article{Harris2020array,
  title = {Array programming with NumPy},
  volume = {585},
  ISSN = {1476-4687},
  url = {http://dx.doi.org/10.1038/s41586-020-2649-2},
  DOI = {10.1038/s41586-020-2649-2},
  number = {7825},
  journal = {Nature},
  publisher = {Springer Science and Business Media LLC},
  author = {Harris,  Charles R. and Millman,  K. Jarrod and van der Walt,  Stéfan J. and Gommers,  Ralf and Virtanen,  Pauli and Cournapeau,  David and Wieser,  Eric and Taylor,  Julian and Berg,  Sebastian and Smith,  Nathaniel J. and Kern,  Robert and Picus,  Matti and Hoyer,  Stephan and van Kerkwijk,  Marten H. and Brett,  Matthew and Haldane,  Allan and del Río,  Jaime Fernández and Wiebe,  Mark and Peterson,  Pearu and Gérard-Marchant,  Pierre and Sheppard,  Kevin and Reddy,  Tyler and Weckesser,  Warren and Abbasi,  Hameer and Gohlke,  Christoph and Oliphant,  Travis E.},
  year = {2020},
  pages = {357–362}
}

@article{Ong2013python,
  title = {Python Materials Genomics (pymatgen): A robust,  open-source python library for materials analysis},
  volume = {68},
  ISSN = {0927-0256},
  url = {http://dx.doi.org/10.1016/j.commatsci.2012.10.028},
  DOI = {10.1016/j.commatsci.2012.10.028},
  journal = {Computational Materials Science},
  publisher = {Elsevier BV},
  author = {Ong,  Shyue Ping and Richards,  William Davidson and Jain,  Anubhav and Hautier,  Geoffroy and Kocher,  Michael and Cholia,  Shreyas and Gunter,  Dan and Chevrier,  Vincent L. and Persson,  Kristin A. and Ceder,  Gerbrand},
  year = {2013},
  pages = {314–319}
}

@inproceedings{Paszke2019pytorch,
  title={PyTorch: An Imperative Style, High-Performance Deep Learning Library},
  author={Paszke, Adam and Gross, Sam and Massa, Francisco and Lerer, Adam and Bradbury, James and Chanan, Gregory and Killeen, Trevor and Lin, Zeming and Gimelshein, Natalia and Antiga, Luca and Desmaison, Alban and Kopf, Andreas and Yang, Edward and DeVito, Zachary and Raison, Martin and Tejani, Alykhan and Chilamkurthy, Sasank and Steiner, Benoit and Fang, Lu and Bai, Junjie and Chintala, Soumith},
  booktitle={Advances in Neural Information Processing Systems},
  volume={32},
  pages={8024--8035},
  year={2019}
}

@article{AguilarSpndola2026nookiin,
  title = {Nookiin: Python software to build commensurable multilayer heterostructures},
  volume = {321},
  ISSN = {0010-4655},
  url = {http://dx.doi.org/10.1016/j.cpc.2025.110011},
  DOI = {10.1016/j.cpc.2025.110011},
  journal = {Computer Physics Communications},
  publisher = {Elsevier BV},
  author = {Aguilar-Spíndola,  Ossiel and Sánchez-Ochoa,  Francisco},
  year = {2026},
  pages = {110011}
}

@article{Zhang2025pyhtstack,
  title = {PyHTStack2D: A Python package for high-throughput homo/hetero stacking of 2D materials},
  volume = {312},
  ISSN = {0010-4655},
  url = {http://dx.doi.org/10.1016/j.cpc.2025.109618},
  DOI = {10.1016/j.cpc.2025.109618},
  journal = {Computer Physics Communications},
  publisher = {Elsevier BV},
  author = {Zhang,  Qian and Yang,  Jinlong and Hu,  Wei},
  year = {2025},
  pages = {109618}
}

@misc{Aditya2026mlm,
  doi = {10.48550/ARXIV.2605.05393},
  url = {https://arxiv.org/abs/2605.05393},
  author = {Aditya,  Anikeya and Mohanty,  Sampad},
  title = {MLM: Multi-Layer Moire -- A Python Package for Generating Commensurate Supercells of Twisted Multilayer Two-Dimensional Materials},
  publisher = {arXiv},
  year = {2026},
  copyright = {arXiv.org perpetual,  non-exclusive license}
}

@article{Ribeiro2006hypothetical,
  title = {Hypothetical hard structures of carbon with cubic symmetry},
  volume = {74},
  ISSN = {1550-235X},
  url = {http://dx.doi.org/10.1103/PhysRevB.74.172101},
  DOI = {10.1103/physrevb.74.172101},
  number = {17},
  journal = {Physical Review B},
  publisher = {American Physical Society (APS)},
  author = {Ribeiro,  Filipe J. and Tangney,  Paul and Louie,  Steven G. and Cohen,  Marvin L.},
  year = {2006}
}

@article{Pickard2010hypothetical,
  title = {Hypothetical low-energy chiral framework structure of group 14 elements},
  volume = {81},
  ISSN = {1550-235X},
  url = {http://dx.doi.org/10.1103/PhysRevB.81.014106},
  DOI = {10.1103/physrevb.81.014106},
  number = {1},
  journal = {Physical Review B},
  publisher = {American Physical Society (APS)},
  author = {Pickard,  Chris J. and Needs,  R. J.},
  year = {2010}
}

@article{Fan2018dcarbon,
  title = {D-carbon: \textit{Ab initio} study of a novel carbon allotrope},
  volume = {149},
  ISSN = {1089-7690},
  url = {http://dx.doi.org/10.1063/1.5037380},
  DOI = {10.1063/1.5037380},
  number = {11},
  journal = {The Journal of Chemical Physics},
  publisher = {AIP Publishing},
  author = {Fan,  Dong and Lu,  Shaohua and Golov,  Andrey A. and Kabanov,  Artem A. and Hu,  Xiaojun},
  year = {2018}
}

@article{Fan2021biphenylene,
  title = {Biphenylene network: A nonbenzenoid carbon allotrope},
  volume = {372},
  ISSN = {1095-9203},
  url = {http://dx.doi.org/10.1126/science.abg4509},
  DOI = {10.1126/science.abg4509},
  number = {6544},
  journal = {Science},
  publisher = {American Association for the Advancement of Science (AAAS)},
  author = {Fan,  Qitang and Yan,  Linghao and Tripp,  Matthias W. and Krejčí,  Ondřej and Dimosthenous,  Stavrina and Kachel,  Stefan R. and Chen,  Mengyi and Foster,  Adam S. and Koert,  Ulrich and Liljeroth,  Peter and Gottfried,  J. Michael},
  year = {2021},
  pages = {852–856}
}

@article{Du2017anew,
  title = {A new type of two-dimensional carbon crystal prepared from 1, 3, 5-trihydroxybenzene},
  volume = {7},
  ISSN = {2045-2322},
  url = {http://dx.doi.org/10.1038/srep40796},
  DOI = {10.1038/srep40796},
  number = {1},
  journal = {Scientific Reports},
  publisher = {Springer Science and Business Media LLC},
  author = {Du,  Qi-Shi and Tang,  Pei-Duo and Huang,  Hua-Lin and Du,  Fang-Li and Huang,  Kai and Xie,  Neng-Zhong and Long,  Si-Yu and Li,  Yan-Ming and Qiu,  Jie-Shan and Huang,  Ri-Bo},
  year = {2017}
}
\end{document}